\documentclass[aps,amsmath,amssymb,superscriptaddress,floatfix,twocolumn]{revtex4-1}
\usepackage{amsmath}
\usepackage{changepage}
\usepackage{epsfig}
\usepackage{epstopdf}
\usepackage[colorlinks=true,
            linkcolor=blue,
            citecolor=blue,
            urlcolor=blue]{hyperref}
\usepackage{lipsum}
\usepackage{booktabs}
\usepackage{multirow}
\usepackage{braket}
\usepackage{multirow}
\usepackage{makecell}
\usepackage{amsmath}
\usepackage{mathtools}
\usepackage{bm}
\makeatletter

\newcommand{\sitableofcontents}{%
  \begin{center}
    \textbf{Contents}
  \end{center}
  \vspace{0.5em}
  \@starttoc{stoc}%
}

\newcommand{\sisection}[1]{%
  \section{#1}%
  \addcontentsline{stoc}{section}{\protect\numberline{\thesection}#1}%
}

\newcommand{\sisubsection}[1]{%
  \subsection{#1}%
  \addcontentsline{stoc}{subsection}{\protect\numberline{\thesubsection}#1}%
}

\makeatother
\begin{document}

\title{Invariant-Characterized Dissipation Immune Dynamics and Quantum Encoding in Cascaded Quantum Systems}

\author{Da-Wei Wang}
\affiliation{School of Physics and Optoelectronic Engineering, Yangtze University, Jingzhou, Hubei 434023, China}
\author{Chengsong Zhao}
\affiliation{College of Sciences, Northeastern University, Shenyang 110819, China}
\author{Tao Shui}
\affiliation{School of Physics and Optoelectronic Engineering, Yangtze University, Jingzhou, Hubei 434023, China}
\author{Wen-Xing Yang}
\email{wenxingyang2@126.com}
\affiliation{School of Physics and Optoelectronic Engineering, Yangtze University, Jingzhou, Hubei 434023, China}
\author{Yu-xi Liu}
\email{yuxiliu@mail.tsinghua.edu.cn}
\affiliation{School of Integrated Circuits, Tsinghua University, Beijing 100084, China}
\affiliation{Frontier Science Center for Quantum Information, Beijing 100084, China}

\begin{abstract}
Dissipation is the major obstacle for the quantum computation and communication. Here, we develop a theory for dynamically protecting dark state spaces in cascaded bosonic networks without additional Hamiltonian controls. For an \(N\)-node network, dynamically complete protection reveals a universal structure of \(N-2\) independent invariants that governs the evolution of the dark parameter space and provides a general framework for quantum information manipulation, while imposing fundamental constraints on quantum information transfer. We find that these constraints can be relaxed by reducing the protected dimensions of the dark space. We further show that, in a four-node network as an example, complete protection of the three-dimensional dark parameter space allows only one independent transmission channel of information, whereas reducing the protected three-dimension to two-dimension enables the protected transfer of an arbitrarily  encoded two-dimensional quantum state. Our results reveal that a higher protection rank does not necessarily lead to greater capability of quantum information transfer.
\end{abstract}

\maketitle

\textcolor{blue}{\textit{Introduction.---}}
Distributed quantum information processing relies on the coherent transmission and manipulation of quantum states among spatially separated nodes~\cite{Kimble2008,Jiang2007,Monroe2014,Reiserer2015,Wehner2018,Awschalom2021}. Waveguides provide natural quantum channels for connecting distant nodes, mediating both coherent interactions and collective dissipation, and have been widely used for quantum state transfer and remote entanglement generation in optical and microwave quantum networks~\cite{Lodahl2017,Kannan2023DirectionalEmission,PhysRevLett.134.023602,PhysRevLett.78.3221,Ritter2012,Axline2018OnDemand,CampagneIbarcq2018,Kurpiers2018,Leung2019,PhysRevLett.124.240502,Magnard2020,Zhong2021,Burkhart2021,PhysRevLett.132.047001}. Unlike bidirectional waveguide networks, cascaded quantum networks employ unidirectional propagation, allowing upstream nodes to influence downstream nodes without reverse waveguide-mediated backaction~\cite{PhysRevLett.70.2269,PhysRevLett.70.2273,PhysRevA.93.062104}. This feedforward structure is very useful for directional quantum information transfer and isolation of quantum dissipation~\cite{PhysRevA.73.043813,Stannigel2012,PhysRevLett.113.237203,Pichler2015,PhysRevA.104.022402,PhysRevA.94.032313,PhysRevResearch.6.033212,z6zz-vw5q,PhysRevX.7.011035,PhysRevLett.118.177401,PhysRevLett.118.133601,PhysRevApplied.17.054021,PhysRevA.108.043703,7gr4-nk6m,PhysRevLett.130.050801}.

Destructive interference between emission pathways can give rise to state decoupling from collective dissipation, including dark states in finite-level systems~\cite{RevModPhys.89.015006,Shore:17,PhysRevLett.129.253601,PRXQuantum.5.030346} and dark collective modes in bosonic systems~\cite{PhysRevLett.108.153603,PhysRevLett.108.153604,PhysRevA.105.053710,PhysRevA.108.043703,7gr4-nk6m}. These states and modes are usually proposed for noiseless quantum information encoding. However, the instantaneous decoupling does not guarantee dissipation immunity throughout the time evolution, because coherent interactions among the nodes and time-dependent node--waveguide couplings can induce mixing between dark and bright modes, analogous to nonadiabatic transitions in stimulated Raman adiabatic passage~\cite{PhysRevA.106.023703,Bergmann_2019,10.1063/1.4916903}. Various quantum-control approaches have been developed to suppress such mixing and control dark-state evolution~\cite{PhysRevA.83.062116,PhysRevLett.116.230503,PhysRevLett.126.113601,PhysRevResearch.3.033027}. More generally, conditions for the dynamical protection of the whole dark state space in the bidirectional waveguide networks have been established through Hamiltonian control~\cite{PhysRevA.111.033718,PhysRevA.77.052301,Wu_2012,PhysRevA.96.042104}.

In contrast to bidirectional waveguide networks, where dark states are decoupled from both back- and forward-propagating collective dissipation channels~\cite{Paulisch2016,Zanner2022,PhysRevLett.129.253601}, cascaded quantum networks possess a single forward collective dissipation channel and therefore generally support a larger dimension of the instantaneous dark state space within the single-excitation subspace~\cite{Pichler2015}. Moreover, the chiral coupling induced by unidirectional propagation eliminates backward leakage channels and does not generally protect the evolution of the whole dark state space. Thus, the conditions in bidirectional waveguide networks are not applicable for dynamical protection of the dark state space in cascaded quantum networks.

Here, we develop a theory for dynamically protecting dark state spaces in cascaded bosonic networks without additional Hamiltonian controls. For an $N$-node network, we derive the complete protection condition and obtain general analytical solutions characterized by $N-2$ independent dynamical invariants, which constrain the evolution of the entire dark parameter space to trajectories parameterized by a single variable. These invariants enable the inverse design of quantum-state routing. However, we find that the complete protection condition imposes intrinsic limitations on quantum information transfer between encoding spaces. To overcome these limitations, we introduce the reduced protection condition by requiring dynamical protection of a selected subspace of the dark parameter space rather than the entire dark parameter space. Counterintuitively, we demonstrate that reducing the protection rank can increase the number of independent transmission channels, thereby enabling the protected transfer of higher-dimensionally encoded quantum states.

\label{sec:model_matching}
\begin{figure}[t]
    \centering
    \includegraphics[width=0.7\linewidth]{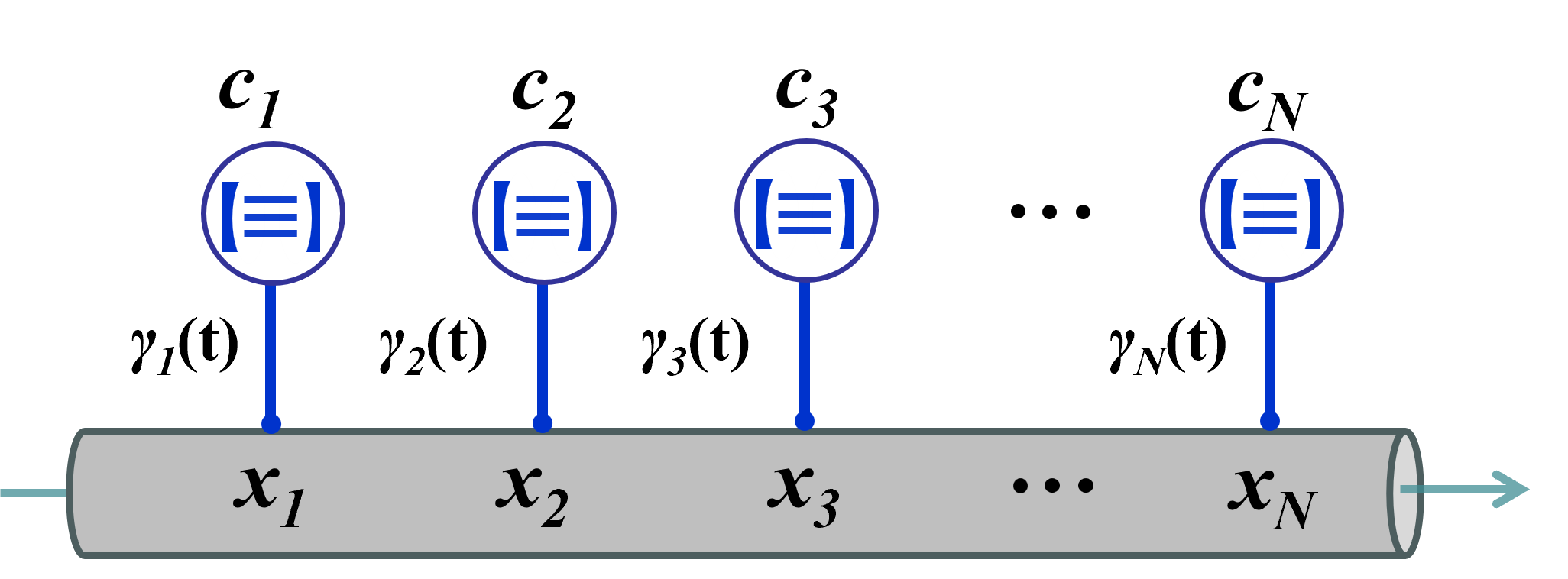}
\caption{
 \(N\) bosonic nodes \(c_j\) are coupled to a unidirectional waveguide through
time-dependent couplings \(\gamma_j(t)\).}
    \label{fig:cascaded_network}
\end{figure}
\textcolor{blue}{\textit{Collective Dissipation and Its Immunity Condition.---}} As schematically shown in Fig.~\ref{fig:cascaded_network}, we consider that \(N\) identical bosonic nodes, located at positions \(x_1<x_2<\cdots<x_N\), are coupled to a unidirectional waveguide, thus they are subject to collective dissipation to the waveguide. We assume that the propagation delays between nodes are negligibly small, while the fixed propagation phases can be absorbed into local redefinitions of the node operators, as detailed in Supplemental Material~\cite{SM}. Let \(\bm c=(c_1,\ldots,c_N)^T\) and \(\bm\gamma(t)=(\gamma_1(t),\ldots,\gamma_N(t))^T\) denote the node-mode operators and the generally complex node-waveguide coupling parameter vector, respectively. In a rotating frame, the system dynamics is governed by~\cite{PhysRevLett.70.2269,PhysRevLett.70.2273}
\begin{equation}
\dot\rho =-i[H_{\rm cas}(t),\rho]+\mathcal D[\mathcal L(t)]\rho ,
\label{eq:master_main}
\end{equation}
where \(\mathcal D[\mathcal L]\rho=\mathcal L\rho \mathcal L^\dagger-\{\mathcal L^\dagger \mathcal L,\rho\}/2\), \(\mathcal L(t)=\sum_j\gamma_j^*(t)c_j\) and \(H_{\rm cas}=\bm c^\dagger K\bm c\), with \(K_{jj}=0\) and \(K_{jk}=\operatorname{sgn}(j-k)\gamma_j\gamma_k^*/(2i)\) for \(j\neq k\). The collective dissipation is described by a single collective jump operator \(\mathcal L(t)\), which couples to the waveguide.
Defining \(\Gamma(t)=\sum_j|\gamma_j(t)|^2\) and the normalized bright parameter vector \(\bm b(t)=\bm\gamma(t)/\sqrt{\Gamma(t)}\), we introduce the bright parameter space \(\mathcal H_B^s(t)=\operatorname{span}\{\bm b(t)\}\). The corresponding collective bright mode \(B(t)=\bm b^\dagger(t)\bm c\) is coupled to the waveguide, with the jump operator \(\mathcal L(t)\) rewritten as \(\mathcal L(t)=\sqrt{\Gamma(t)}B(t)\).

The orthogonal complement of the bright parameter space defines the dark parameter space \(\mathcal H_D^s(t)=\bm b^\perp(t)\), spanned by \(N-1\) orthonormal dark parameter vectors \(\{\bm d_\mu(t)\}_{\mu=1}^{N-1}\), which define the corresponding dark mode operators \(D_\mu(t)=\bm d_\mu^\dagger(t)\bm c\). The vacuum and all states generated by excitations of these dark modes span the dark state space \(\mathcal H_D(t)=\ker\mathcal L(t)=\{|\psi\rangle:\mathcal L(t)|\psi\rangle=0\}\), whose orthogonal complement defines the bright state space \(\mathcal H_B(t)=\mathcal H_D^\perp(t)\). In the single-excitation subspace, the bright and dark parameter vectors correspond to the bright state \(|B(t)\rangle=B^\dagger(t)|0\rangle\) and dark states \(|D_\mu(t)\rangle=D_\mu^\dagger(t)|0\rangle\), respectively, which span the corresponding single-excitation bright and dark state spaces \(\mathcal H_B^{(1)}(t)\) and \(\mathcal H_D^{(1)}(t)\).
Thus, at any given instant, these dark modes are decoupled from collective dissipation. However, the time dependent node-waveguide couplings \(\bm\gamma(t)\) and coherent interactions among the nodes \(H_{\rm cas}\) induced by the waveguide mix bright and dark modes, leading to the information leakage out of the dark state space.

To derive the condition for dynamical protection of the dark state space, we rewrite the coherent Hamiltonian $H_{\rm cas}$ via the bright and dark operators as
\begin{equation}
H_{\rm eff}=
\bm{\widetilde C}^\dagger
h_{\rm eff}
\bm{\widetilde C},
\qquad
h_{\rm eff}
=
\mathcal E^\dagger K\mathcal E
-i\mathcal E^\dagger\dot{\mathcal E},
\end{equation}
with \(\bm{\widetilde C}=(\hat B,\hat D_1,\ldots,\hat D_{N-1})^T\) and the transformation matrix \(\mathcal E=(\bm b,\bm d_1,\ldots,\bm d_{N-1})\) formed by the bright and dark parameter vectors, where $\bm b$ and $\bm d_\mu$ with $\mu=1,\cdots,N-1$ correspond to column vectors of the matrix \(\mathcal E\). The first term of $h_{\rm eff}$ describes the coherent interactions between the bright and dark modes, while the second one is from variation of the time dependent basis. In particular, the coupling terms of the bright and dark modes in the Hamiltonian $H_{\rm eff}$ is given as
\begin{equation}
H_{\rm BD}
=
\sum_{\mu=1}^{N-1}
\left[
(h_{\rm eff})_{\mu B}
\hat D_\mu^\dagger\hat B
+\mathrm{H.c.}
\right],
\label{eq:mix}
\end{equation}
with $(h_{\rm eff})_{\mu B}=\bm d_\mu^\dagger(K\bm b-i\dot{\bm b})$. Dynamical protection of the entire dark state space requires \(H_{\rm BD}=0\), which is equivalent to
\begin{equation}
P_D(t)\left[K(t)\bm b(t)-i\dot{\bm b}(t)\right]=0,
\label{eq:gauge_independent_matching_main}
\end{equation}
with the projector \(P_D=I-\bm b(t)\bm b^\dagger(t)\) onto the dark parameter space, where $\bm b(t)\bm b^\dagger(t)$ is the projector onto the bright parameter space. It is clear that Eq.~\eqref{eq:gauge_independent_matching_main} does not depend on the choice of the basis of the dark parameter space.

Equation~\eqref{eq:gauge_independent_matching_main} ensures that the entire dark parameter space remains dynamically closed, preventing excitations of dark modes from leaking into the bright mode. We refer to this as the complete protection condition. For the particle number-conserved linear dynamics considered here, this condition ensures dynamical protection of the entire dark state space. Equation~\eqref{eq:gauge_independent_matching_main} is closely related to the dynamical protection conditions for time-dependent decoherence-free subspaces~\cite{PhysRevA.77.052301,Wu_2012,PhysRevA.96.042104} via the Hamiltonian control. However, as shown below, the dynamical protection in the cascaded network derived from Eq.~\eqref{eq:gauge_independent_matching_main} is determined by the coupling vector \(\bm\gamma(t)\), not by the Hamiltonian control engineering.

\textcolor{blue}{\textit{Dynamical Invariants and  Evolution of Protected Dark State.---}}
To further give solution of dynamical protection conditions from Eq.~\eqref{eq:gauge_independent_matching_main}, we rewrite each node-waveguide coupling strength as \(\gamma_j(t)=\sqrt{\Gamma(t)p_j(t)}\,e^{i\phi_j(t)}\), with normalized coupling strength \(p_j=|\gamma_j|^2/\Gamma(t)\) and \(\sum_j p_j=1\). In this case,   we can derive
\begin{equation}
\dot p_j
=
\Gamma(t) p_j Q_j[\bm p],
\quad
j=1,\ldots,N ,
\label{eq:probability_flow_main}
\end{equation}
from Eq.~\eqref{eq:gauge_independent_matching_main}, where \(Q_j[\bm p]=\sum_{k>j}p_k-\sum_{k<j}p_k\) with the normalized coupling strength vector ${\bm p(t)}=(p_1(t),\cdots,p_N(t))$ . The phases $\phi_j(t)$ satisfy \(\dot\phi_j=\lambda(t)\) for all \(j\), where \(\lambda(t)=\bm b^\dagger\left(K\bm b-i\dot{\bm b}\right)\in\mathbb{R}\)~\cite{SM}. Hence, all phases $\phi_j(t)\equiv \phi(t)$ are the same after each initial phase $\phi_j(0)$ is absorbed by redefining the operator $c_j$ of the node mode. We know that the common phase $\phi(t)$ is physically irrelevant. Thus, the complete protection dynamics is determined by variations of positive real coupling strengths in Eq.~\eqref{eq:probability_flow_main}.

To obtain the solution of Eq.~\eqref{eq:probability_flow_main}, we introduce the cumulative normalized coupling strengths \(F_m=\sum_{j=1}^{m}p_j\). For \(j<k\leq m\), the term \(p_jp_k\) appears with opposite signs in \(\dot p_j\) and \(\dot p_k\), and thus is cancelled when \(F_m\) is derived. Thus, we derive
\begin{equation}
\dot F_m
=
\Gamma(t) F_m(1-F_m),
\label{eq:cumulative_logistic_flow_main}
\end{equation}
from Eq.~\eqref{eq:probability_flow_main} with $m=1,\ldots,N-1 $~\cite{SM}. Introducing the reduced time \(\tau(t)=\int_0^t\Gamma(t')\,dt'\) and using the logit transformation $\operatorname{logit}x=\ln[x/(1-x)]$, Eq.~\eqref{eq:cumulative_logistic_flow_main} gives $\operatorname{logit}F_m(t)=\operatorname{logit}F_m(0)+\tau(t)$. Since all cumulative logits undergo the same translation $\tau(t)$, their adjacent differences remain constant, yielding $N-2$ independent dynamical invariants:
\begin{equation}
\begin{aligned}
\Delta_m
&=\operatorname{logit}F_m(t)-\operatorname{logit}F_{m+1}(t)\\
&=\ln\frac{F_m(0)[1-F_{m+1}(0)]}{F_{m+1}(0)[1-F_m(0)]}，
\end{aligned}
\label{eq:invariants}
\end{equation}
with $m=1,\ldots,N-2$ and $\Delta_m <0$. It is clear that these invariants are only determined by the initial value ${\bm p}(0)$ of the normalized coupling strength vector $\bm p(t)$. Based on these invariants, we introduce $s(t)=\tau(t)+\kappa_1$ and $a_m=\sum_{\ell=1}^{m-1}\Delta_\ell$, with $a_1=0$. The general solution can then be expressed as $F_m(t)=\sigma[s(t)-a_m]$, where $\sigma(x)=(1+e^{-x})^{-1}$ and $\kappa_1=\operatorname{logit}F_1(0)$. Using $p_j=F_j-F_{j-1}$, with $F_0=0$ and $F_N=1$, we obtain
\begin{equation}
\begin{aligned}
p_1(t)&=\sigma[s(t)],\\
p_j(t)&=\sigma[s(t)-a_j]-\sigma[s(t)-a_{j-1}], 2\leq j\leq N-1,\\
p_N(t)&=1-\sigma[s(t)-a_{N-1}].
\end{aligned}
\label{eq:normalized_coupling_trajectory}
\end{equation}

Equation~\eqref{eq:normalized_coupling_trajectory} provides the analytical solution for the protected trajectories of the normalized coupling strength vector $\bm p(t)$ under the complete protection condition. From Eqs.~\eqref{eq:invariants} and \eqref{eq:normalized_coupling_trajectory}, we identify two complementary approaches to constructing protected trajectories. In the forward construction, the dynamical invariants $\Delta_m$ are uniquely determined by the given initial values of $p_j(0)$ through Eq.~\eqref{eq:invariants}, and the corresponding protected trajectory is then obtained from Eq.~\eqref{eq:normalized_coupling_trajectory}. In the inverse case, to realize a desired protected trajectory, one can set the corresponding dynamical invariants $\Delta_m$ and the initial value $p_1(0)$, from which the remaining initial normalized coupling strengths $p_2(0),\ldots,p_N(0)$ are obtained using Eq.~\eqref{eq:normalized_coupling_trajectory} at $t=0$. In both cases, the total coupling strength $\Gamma(t)=\dot{s}(t)$ controls the speed of evolution along the protected trajectory without altering its geometric shape.

\begin{figure}[t]
\centering
\includegraphics[width=0.85\linewidth]{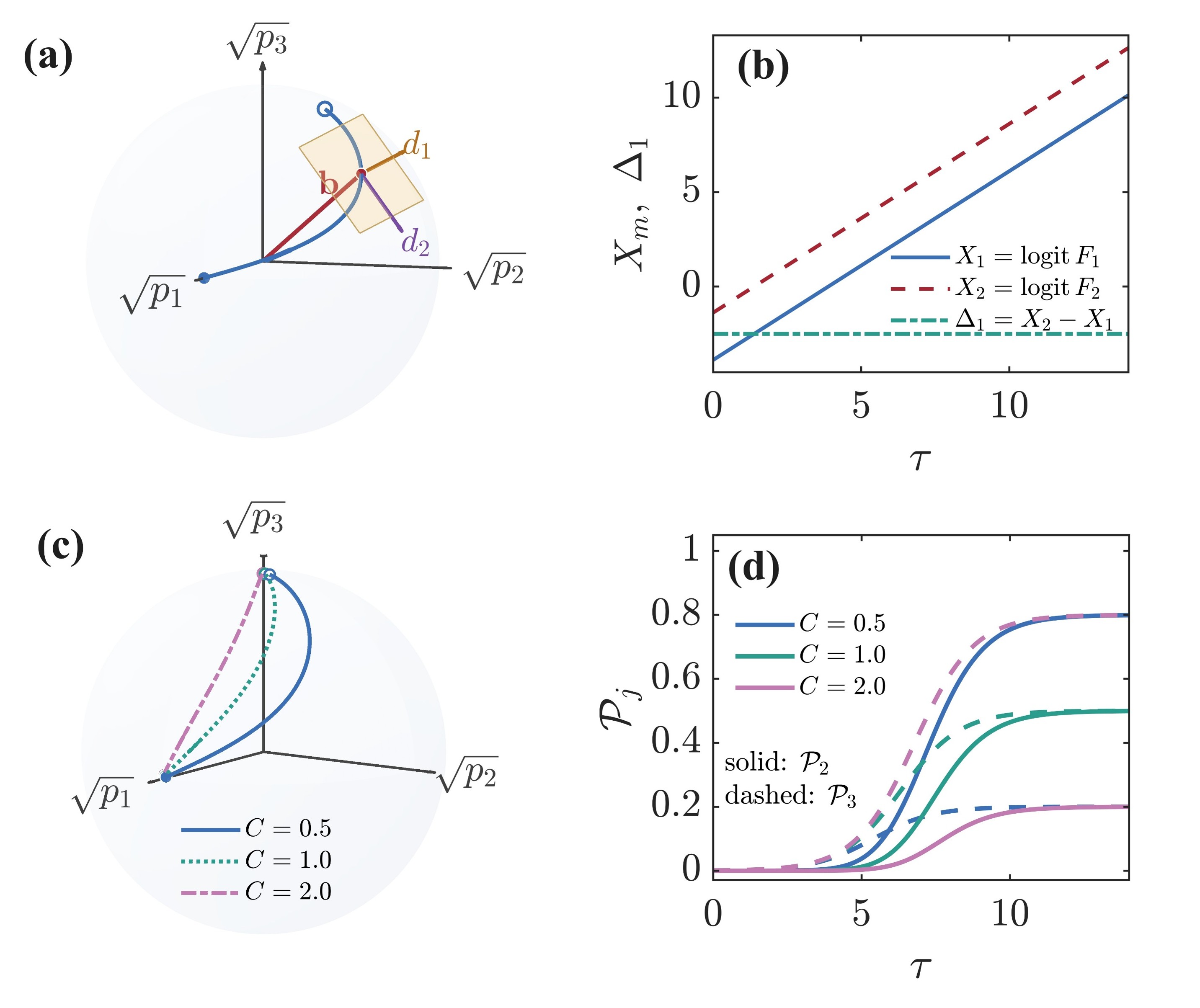}
\caption{
(a) Bright parameter vector evolution and the corresponding instantaneous dark parameter space for the initial normalized coupling strengths $(p_1(0),p_2(0),p_3(0))=(0.02,0.18,0.8)$.
(b) Evolution of the cumulative logits and the invariant $\Delta_1$ corresponding to the same initial conditions.
(c) Protected bright parameter vector trajectories for $C=0.5$, $1$, and $2$.
(d) Protected quantum state routing for different $C$, with solid (dashed) lines denoting $\mathcal P_2$ ($\mathcal P_3$).
Here $p_1(0)=0.0009$, $p_1(\tau_f)=0.9991$, and $\tau_f\simeq14.02$ in panels (c) and (d).
}
\label{fig:three_node}
\end{figure}

We illustrate the forward construction using a three-node cascaded network. For the initial normalized coupling strengths $(p_1(0),p_2(0),p_3(0))=(0.02,0.18,0.80)$, Eq.~\eqref{eq:invariants} gives a single dynamical invariant $\Delta_1=\ln(4/49)$. The corresponding protected trajectory $\bm p(t)$ is then obtained directly from Eq.~\eqref{eq:normalized_coupling_trajectory}. Figure~\ref{fig:three_node}(a) illustrates the bright parameter vector trajectory and the associated instantaneous dark parameter space at a certain time, while Fig.~\ref{fig:three_node}(b) shows two cumulative logits that maintain a constant difference $\Delta_1$ throughout the evolution. Since the trajectory is constructed from the exact solution of the complete protection condition in Eq.~\eqref{eq:gauge_independent_matching_main}, the entire dark state space remains dynamically protected.

We next consider a three-node cascaded network to illustrate how a desired quantum state routing can be used to determine the dynamical invariant and construct the corresponding protected trajectory. In the single-excitation subspace, we aim to realize quantum state routing from the first node to the two downstream nodes, i.e., $|1\rangle_1\longrightarrow-\cos\eta_f|1\rangle_2-\sin\eta_f|1\rangle_3,$ where $|1\rangle_j=c_j^\dagger|0\rangle$ and $|0\rangle$ is the joint vacuum state and $\eta_f$ specifies the desired downstream splitting ratio. To realize this routing, we construct a time-dependent dark state $|D_1\rangle=\cos\theta|1\rangle_1-\sin\theta(\cos\eta|1\rangle_2+\sin\eta|1\rangle_3)$ with the boundary conditions $\theta(0)\simeq0$, $\theta(\tau_f)\simeq\pi/2$, and $\eta(\tau_f)=\eta_f$. From the orthogonality between the bright and dark states, we choose the corresponding bright state as $|B\rangle=\sin\theta|1\rangle_1+\cos\theta(\cos\eta|1\rangle_2+\sin\eta|1\rangle_3)$ and the other orthonormal dark state as $|D_2\rangle=-\sin\eta|1\rangle_2+\cos\eta|1\rangle_3$. In this case, the corresponding coupling vector is given by $\bm\gamma=\sqrt{\Gamma}(\sin\theta,\cos\theta\cos\eta,\cos\theta\sin\eta)^T$, where $\Gamma=\sum_{j=1}^3|\gamma_j|^2$. Then the normalized coupling strengths are $p_1=\sin^2\theta$, $p_2=\cos^2\theta\cos^2\eta$, and $p_3=\cos^2\theta\sin^2\eta$.

Under the complete protection condition, $|D_1\rangle$ evolves without coupling to either $|B\rangle$ or $|D_2\rangle$~\cite{SM}. Substituting the normalized coupling strengths into Eq.~\eqref{eq:invariants}, we obtain the invariant $\Delta_1=\ln[C^2/(1+C^2)]$ with $C=\sin\theta\tan\eta$. For the desired quantum state routing, the boundary conditions $\theta(\tau_f)\simeq\pi/2$ and $\eta(\tau_f)=\eta_f$ give $C\simeq\tan\eta_f$. Consequently, the final populations of the two downstream nodes are given by
\begin{equation}
\mathcal P_2(\tau_f)
\simeq\cos^2\eta_f=1-e^{\Delta_1},
\mathcal P_3(\tau_f)
\simeq\sin^2\eta_f=e^{\Delta_1}.
\label{eq:three_node_branching_main}
\end{equation}
Equation~\eqref{eq:three_node_branching_main} establishes a direct relationship between the downstream splitting ratio and the dynamical invariant $\Delta_1$, allowing us to determine the invariant from a desired splitting ratio. The initial boundary condition $\theta(0)\simeq0$ requires $p_1(0)=\epsilon_i\ll1$ but leaves $p_2(0)$ and $p_3(0)$ undetermined. With $\Delta_1$ and $p_1(0)$ specified, the remaining initial normalized coupling strengths and the corresponding protected trajectory are uniquely determined by Eq.~\eqref{eq:normalized_coupling_trajectory}. Figure~\ref{fig:three_node}(c) illustrates the protected trajectories for $C=0.5,1,$ and $2$ with the same initial $p_1(0)$, while Fig.~\ref{fig:three_node}(d) shows the corresponding downstream populations. The general construction of $N$-node routing and its verification using a four-node cascaded network are presented in SM.

\textcolor{blue}{\textit{Quantum Encoding of Dark State.---}}We now show the quantum encoding of dark states and state transfer by using a four-node cascade network as example, whose instantaneous dark parameter space has three dimensions. The node-waveguide coupling is parameterized as $\bm\gamma=\sqrt{\Gamma}(\sin\theta\cos\eta_{\rm u},\sin\theta\sin\eta_{\rm u},\cos\theta\cos\eta_{\rm d},\cos\theta\sin\eta_{\rm d})^T$. We aim to transfer a encoded superposition, e.g., from the nodes $1$ and $2$ to the nodes $3$ and $4$, i.e.,
\begin{equation}
\alpha|1\rangle_1+\beta|1\rangle_2
\longrightarrow
\alpha|1\rangle_3+\beta|1\rangle_4,
\label{eq:11}
\end{equation}
where the upstream and downstream encoding spaces are $\mathcal H_{\rm u}=\operatorname{span}\{|1\rangle_1,|1\rangle_2\}$ and $\mathcal H_{\rm d}=\operatorname{span}\{|1\rangle_3,|1\rangle_4\}$, with the corresponding projectors $P_{\rm u}=|1\rangle_1\,{}_1\langle1|+|1\rangle_2\,{}_2\langle1|$ and $P_{\rm d}=|1\rangle_3\,{}_3\langle1|+|1\rangle_4\,{}_4\langle1|$.

We first examine whether the state transfer as shown in Eq.~(\ref{eq:11}) can be realized based on complete protection condition in Eq.~(\ref{eq:probability_flow_main}). In this case, the bright state can be constructed as $|B\rangle=\sin\theta|B_{\rm u}\rangle+\cos\theta|B_{\rm d}\rangle$, and the corresponding single-excitation dark state space $\mathcal H_D^{(1)}$ is spanned by $\{|D_{\rm u}\rangle,|D_{\rm m}\rangle,|D_{\rm d}\rangle\}$, with $|B_{\rm u}\rangle=\cos\eta_{\rm u}|1\rangle_1+\sin\eta_{\rm u}|1\rangle_2$, $|B_{\rm d}\rangle=\cos\eta_{\rm d}|1\rangle_3+\sin\eta_{\rm d}|1\rangle_4$, $|D_{\rm u}\rangle=-\sin\eta_{\rm u}|1\rangle_1+\cos\eta_{\rm u}|1\rangle_2$, $|D_{\rm d}\rangle=-\sin\eta_{\rm d}|1\rangle_3+\cos\eta_{\rm d}|1\rangle_4$, and $|D_{\rm m}\rangle=\cos\theta|B_{\rm u}\rangle-\sin\theta|B_{\rm d}\rangle$. With the variation of $\theta(t)$ from $\theta(0)\simeq0$ to $\theta(\tau_f)\simeq\pi/2$, the dark state $|D_{\rm m}\rangle$ evolves from $|B_{\rm u}\rangle$ to $-|B_{\rm d}\rangle$, while $|D_{\rm u}\rangle$ and $|D_{\rm d}\rangle$ remain confined to the encoding spaces $\mathcal H_{\rm u}$ and $\mathcal H_{\rm d}$, respectively.

\begin{figure}[t]
    \centering
    \includegraphics[width=0.85\linewidth]{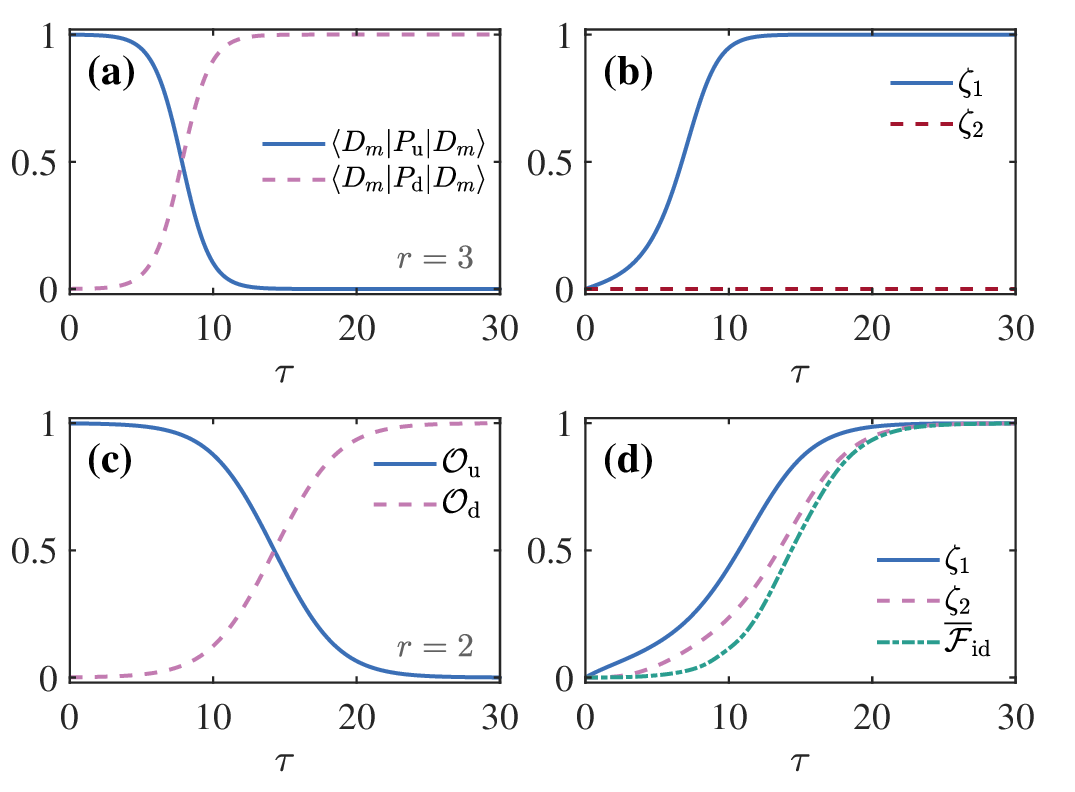}
\caption{
(a,b) Projection weights of $|D_{\rm m}(t)\rangle$ onto the upstream and downstream encoding spaces and the transfer singular values $\zeta_{1,2}$ under the complete protection condition.
(c) Protected-subspace overlaps with $\mathcal H_{\rm u}$ and $\mathcal H_{\rm d}$ under the reduced protection condition.
(d) Transfer singular values $\zeta_{1,2}$ and average logical-state fidelity $\overline{\mathcal F}_{\rm id}$ under the reduced protection condition.
Parameters: $\tau_f=30$ and $\Gamma_0=1$; for complete protection, $\theta(0)=0.02$ and $\eta_u(0)=\eta_d(0)=\arctan(\sqrt{0.2/0.8})$; for reduced protection,
$q(0)=(0.02,0.04,0,0)^T$ and $\xi=\pi/4$.
}
    \label{fig:four_node_rank_two_main}
\end{figure}

For an arbitrary input encoded state $|\psi_{\rm in}\rangle=\alpha|1\rangle_1+\beta|1\rangle_2$, it can be expressed as $|\psi_{\rm in}\rangle\simeq c_{\rm m}|D_{\rm m}(0)\rangle+c_{\rm u}|D_{\rm u}(0)\rangle$. Under the complete protection condition, the initial state evolves into \(|\psi_{\rm f}\rangle\simeq-c_{\rm m}|B_{\rm d}(\tau_f)\rangle+c_{\rm u}|D_{\rm u}(\tau_f)\rangle\), indicating that only the initial component \(|D_{\rm m}(0)\rangle\) is transferred to the downstream encoding space \(\mathcal H_{\rm d}\). This transfer is illustrated in Fig.~\ref{fig:four_node_rank_two_main}(a) by the projection weights of \(|D_{\rm m}(t)\rangle\) onto the upstream and downstream encoding spaces. To show this results independence of the encoding basis choice, we analyze the singular values $\zeta_1$ and $\zeta_2$ of the transfer matrix
\begin{equation}
M_{\rm ud}(\tau)
=
E_{\rm d}^{\dagger}U_{\rm eff}(\tau)E_{\rm u},
\label{eq:four_node_Mud_main}
\end{equation}
where $E_{\rm u}=(|1\rangle_1,|1\rangle_2)$ and $E_{\rm d}=(|1\rangle_3,|1\rangle_4)$ are orthogonal basis matrices of the upstream and downstream encoding spaces, respectively. Here, $U_{\rm eff}(\tau)$ is the effective single-excitation propagator generated by $\mathcal K[\bm b(\tau)]-i\bm b(\tau)\bm b^\dagger(\tau)/2$, where $\mathcal K=K/\Gamma$, with $U_{\rm eff}(0)=I$. Under arbitrary unitary basis transformations $E_{\rm u}\to E_{\rm u}V_{\rm u}$ and $E_{\rm d}\to E_{\rm d}V_{\rm d}$ with transformation matrices $V_{\rm u}$ and $V_{\rm d}$ in Hilbert spaces $\mathcal H_{\rm u}$ and $\mathcal H_{\rm d}$, the transfer matrix transforms as $M_{\rm ud}\to V_{\rm d}^\dagger M_{\rm ud}V_{\rm u}$. Its singular values and rank therefore remain unchanged, ensuring that the transmission capability is independent of the encoding basis choice~\cite{SM}. As shown in Fig.~\ref{fig:four_node_rank_two_main}(b), under the complete protection condition, $\zeta_1$ approaches unity while $\zeta_2$ remains zero throughout the evolution, confirming that only one independent component of the encoded state can be transferred to downstream space.
Thus, the complete protection condition preserves the three-dimensional single-excitation dark state space but supports only one independent channel for transferring one component in the two-dimensional encoding spaces.

To enable the protected transfer of an arbitrary two-dimensional encoded state, we relax the complete protection condition by requiring dynamical protection of only a selected two-dimensional subspace of the three-dimensional single-excitation dark state space. For this purpose, we design a protected subspace that evolves from the upstream encoding space $\mathcal H_{\rm u}$ to the downstream encoding space $\mathcal H_{\rm d}$. Its projector $P_2(\tau)$ should therefore satisfy the boundary conditions $P_2(0)\simeq P_{\rm u}$ and $P_2(\tau_f)\simeq P_{\rm d}$. The protected trajectory and the corresponding coupling vector are constructed by imposing dynamical closure of this subspace together with these boundary conditions~\cite{SM}. To characterize the evolution of the protected subspace, we define the overlaps $\mathcal O_{\rm l}(\tau)=\operatorname{Tr}[P_2(\tau)P_{\rm l}]/2$ with ${\rm l=u,d}$. As shown in Fig.~\ref{fig:four_node_rank_two_main}(c), $\mathcal O_{\rm u}$ decreases from nearly unity to zero, while $\mathcal O_{\rm d}$ approaches unity, demonstrating the evolution of the protected two-dimensional subspace from the upstream to the downstream encoding space. To characterize the transmission capability, we calculate the singular values of $M_{\rm ud}(\tau)$. As shown in Fig.~\ref{fig:four_node_rank_two_main}(d), both singular values approach unity at $\tau_f$, indicating nearly lossless transmission through two independent channels. To further verify that the transfer realizes the expected logical mapping, we use the average logical-state transfer fidelity $\overline{\mathcal F}_{\rm id}$~\cite{Pedersen2007}, which also approaches unity, confirming that the relative amplitudes and phases of the encoded state are preserved. These results demonstrate that reducing the dimension of the protected subspace can increase the number of independently protected transmission channels.

Motivated by the above example, we now generalize the dynamical protection of a selected subspace of the dark parameter space to an arbitrary dimension. Consider an $r$-dimensional parameter subspace $\mathcal S_r(\tau)$ of the dark parameter space $\mathcal H_D^s(\tau)$, spanned by a set of orthonormal dark parameter vectors $W(\tau)=(\bm w_1(\tau),\ldots,\bm w_r(\tau))$, with $W^\dagger W=I_r$, $\bm b^\dagger W=0$, and projector $P_r=WW^\dagger$. Requiring that this subspace remain dynamically closed gives~\cite{SM}
\begin{equation}
\bigl(I-P_r\bigr)\bigl(\mathcal K W-iW'\bigr)=0.
\label{eq:rank_r_matching_main}
\end{equation}
Here, the prime denotes differentiation with respect to $\tau$, and $I-P_r$ projects onto the complement of $\mathcal S_r(\tau)$, including the bright parameter space and the remaining dark parameter subspace. We refer to this condition as the reduced protection condition and define the dimension $r=\dim\mathcal S_r$ as the protection rank. In the single-excitation subspace, the protection rank also gives the dimension of the corresponding protected state subspace. For $r=N-1$, this condition is equivalent to the complete protection condition in Eq.~\eqref{eq:gauge_independent_matching_main}, whereas for $r<N-1$, it requires dynamical protection of a selected parameter subspace without imposing protection on the whole dark parameter space. The four-node example demonstrates that reducing the protection rank from $r=3$ to $r=2$ can increase the number of independent transmission channels from one to two. This reveals that a higher protection rank does not necessarily lead to greater  capability of quantum information transfer.

\textcolor{blue}{\textit{Robustness.---}}
We finally examine the robustness of the complete protection condition against small coupling-amplitude errors, i.e., Eq.~(\ref{eq:gauge_independent_matching_main}) is not exactly zero, but has a small error. Since Eq.~(\ref{eq:gauge_independent_matching_main}) determines the dark parameter space trajectory through the invariants $\Delta_m$ and its evolution rate through $\Gamma(t)$, coupling-amplitude errors can cause either a trajectory mismatch or an evolution rate mismatch. For both types of mismatch, we obtain
\begin{equation}
\max_{t\in [0,T]} \mathcal E_{\rm BD}(t)=O(\epsilon),\quad
\max_{t\in[0,T]}\langle P_{\rm B}(t)\rangle_{\rm D}=O(\epsilon^2),
\label{eq:robustness_scaling}
\end{equation}
with the error strength $\epsilon$ and $\mathcal E_{\rm BD}(t)=\|P_{\rm D}^{\rm a}(K^{\rm a}\bm b^{\rm a}-i\dot{\bm b}^{\rm a})\|$. Here, the superscript ``${\rm a}$" denotes actual quantities. $P_{\rm B}(t)=\bm b^{\rm a}(t)\bm b^{{\rm a}\dagger}(t)$ represents the projector onto the actual single-excitation bright state space, and $\langle\cdot\rangle_{\rm D}$ denotes averaging over an orthonormal basis of the initial single-excitation dark state space. These results demonstrate that small error $\epsilon$, between the actual bright parameter vector ${\bm b^{\rm a}(t)}$ and an ideal value ${\bm b(t)}$ for $\mathcal E_{\rm BD}(t)=0$, induces first-order deviations from the complete protection condition but only second-order leakage into the bright state. The analytical derivations and numerical verification for both error mechanisms are provided in~\cite{SM}.

\textcolor{blue}{\textit{Conclusion.---}} We have established a framework for dynamically protecting dark state spaces in cascaded bosonic networks without additional Hamiltonian controls. Under the complete protection condition, we obtain $N-2$ independent dynamical invariants and general analytical solutions for protected trajectories, enabling the inverse design of quantum-state routing. We further introduce the reduced protection condition and demonstrate that reducing the protection rank can enhance quantum information transfer capability. Moreover, small coupling-amplitude errors induce first-order protection residuals but only second-order bright-state occupation and radiative loss. These results provide a basis for task-oriented dynamical protection and quantum information transport in cascaded quantum networks.


\textcolor{blue}{\emph{Acknowledgments.---}}
D.W. is supported by the National Natural Science Foundation of China under Grant No. 12605039.
Y.X is supported by the National Natural Science Foundation of China under Grant No. 92365209.

\textcolor{blue}{\emph{Data availability.---}}The data that support the findings of this article are not publicly available. The data are available from the authors upon reasonable request.

\bibliography{dark}

\begin{thebibliography}{61}%
\makeatletter
\providecommand \@ifxundefined [1]{%
 \@ifx{#1\undefined}
}%
\providecommand \@ifnum [1]{%
 \ifnum #1\expandafter \@firstoftwo
 \else \expandafter \@secondoftwo
 \fi
}%
\providecommand \@ifx [1]{%
 \ifx #1\expandafter \@firstoftwo
 \else \expandafter \@secondoftwo
 \fi
}%
\providecommand \natexlab [1]{#1}%
\providecommand \enquote  [1]{``#1''}%
\providecommand \bibnamefont  [1]{#1}%
\providecommand \bibfnamefont [1]{#1}%
\providecommand \citenamefont [1]{#1}%
\providecommand \href@noop [0]{\@secondoftwo}%
\providecommand \href [0]{\begingroup \@sanitize@url \@href}%
\providecommand \@href[1]{\@@startlink{#1}\@@href}%
\providecommand \@@href[1]{\endgroup#1\@@endlink}%
\providecommand \@sanitize@url [0]{\catcode `\\12\catcode `\$12\catcode
  `\&12\catcode `\#12\catcode `\^12\catcode `\_12\catcode `\%12\relax}%
\providecommand \@@startlink[1]{}%
\providecommand \@@endlink[0]{}%
\providecommand \url  [0]{\begingroup\@sanitize@url \@url }%
\providecommand \@url [1]{\endgroup\@href {#1}{\urlprefix }}%
\providecommand \urlprefix  [0]{URL }%
\providecommand \Eprint [0]{\href }%
\providecommand \doibase [0]{http://dx.doi.org/}%
\providecommand \selectlanguage [0]{\@gobble}%
\providecommand \bibinfo  [0]{\@secondoftwo}%
\providecommand \bibfield  [0]{\@secondoftwo}%
\providecommand \translation [1]{[#1]}%
\providecommand \BibitemOpen [0]{}%
\providecommand \bibitemStop [0]{}%
\providecommand \bibitemNoStop [0]{.\EOS\space}%
\providecommand \EOS [0]{\spacefactor3000\relax}%
\providecommand \BibitemShut  [1]{\csname bibitem#1\endcsname}%
\let\auto@bib@innerbib\@empty
\bibitem [{\citenamefont {Kimble}(2008)}]{Kimble2008}%
  \BibitemOpen
  \bibfield  {author} {\bibinfo {author} {\bibfnamefont {H.~J.}\ \bibnamefont
  {Kimble}},\ }\href {\doibase 10.1038/nature07127} {\bibfield  {journal}
  {\bibinfo  {journal} {Nature}\ }\textbf {\bibinfo {volume} {453}},\ \bibinfo
  {pages} {1023} (\bibinfo {year} {2008})}\BibitemShut {NoStop}%
\bibitem [{\citenamefont {Jiang}\ \emph {et~al.}(2007)\citenamefont {Jiang},
  \citenamefont {Taylor}, \citenamefont {S{\o}rensen},\ and\ \citenamefont
  {Lukin}}]{Jiang2007}%
  \BibitemOpen
  \bibfield  {author} {\bibinfo {author} {\bibfnamefont {L.}~\bibnamefont
  {Jiang}}, \bibinfo {author} {\bibfnamefont {J.~M.}\ \bibnamefont {Taylor}},
  \bibinfo {author} {\bibfnamefont {A.~S.}\ \bibnamefont {S{\o}rensen}}, \ and\
  \bibinfo {author} {\bibfnamefont {M.~D.}\ \bibnamefont {Lukin}},\ }\href
  {\doibase 10.1103/PhysRevA.76.062323} {\bibfield  {journal} {\bibinfo
  {journal} {Phys. Rev. A}\ }\textbf {\bibinfo {volume} {76}},\ \bibinfo
  {pages} {062323} (\bibinfo {year} {2007})}\BibitemShut {NoStop}%
\bibitem [{\citenamefont {Monroe}\ \emph {et~al.}(2014)\citenamefont {Monroe},
  \citenamefont {Raussendorf}, \citenamefont {Ruthven}, \citenamefont {Brown},
  \citenamefont {Maunz}, \citenamefont {Duan},\ and\ \citenamefont
  {Kim}}]{Monroe2014}%
  \BibitemOpen
  \bibfield  {author} {\bibinfo {author} {\bibfnamefont {C.}~\bibnamefont
  {Monroe}}, \bibinfo {author} {\bibfnamefont {R.}~\bibnamefont {Raussendorf}},
  \bibinfo {author} {\bibfnamefont {A.}~\bibnamefont {Ruthven}}, \bibinfo
  {author} {\bibfnamefont {K.~R.}\ \bibnamefont {Brown}}, \bibinfo {author}
  {\bibfnamefont {P.}~\bibnamefont {Maunz}}, \bibinfo {author} {\bibfnamefont
  {L.-M.}\ \bibnamefont {Duan}}, \ and\ \bibinfo {author} {\bibfnamefont
  {J.}~\bibnamefont {Kim}},\ }\href {\doibase 10.1103/PhysRevA.89.022317}
  {\bibfield  {journal} {\bibinfo  {journal} {Phys. Rev. A}\ }\textbf {\bibinfo
  {volume} {89}},\ \bibinfo {pages} {022317} (\bibinfo {year}
  {2014})}\BibitemShut {NoStop}%
\bibitem [{\citenamefont {Reiserer}\ and\ \citenamefont
  {Rempe}(2015)}]{Reiserer2015}%
  \BibitemOpen
  \bibfield  {author} {\bibinfo {author} {\bibfnamefont {A.}~\bibnamefont
  {Reiserer}}\ and\ \bibinfo {author} {\bibfnamefont {G.}~\bibnamefont
  {Rempe}},\ }\href {\doibase 10.1103/RevModPhys.87.1379} {\bibfield  {journal}
  {\bibinfo  {journal} {Rev. Mod. Phys.}\ }\textbf {\bibinfo {volume} {87}},\
  \bibinfo {pages} {1379} (\bibinfo {year} {2015})}\BibitemShut {NoStop}%
\bibitem [{\citenamefont {Wehner}\ \emph {et~al.}(2018)\citenamefont {Wehner},
  \citenamefont {Elkouss},\ and\ \citenamefont {Hanson}}]{Wehner2018}%
  \BibitemOpen
  \bibfield  {author} {\bibinfo {author} {\bibfnamefont {S.}~\bibnamefont
  {Wehner}}, \bibinfo {author} {\bibfnamefont {D.}~\bibnamefont {Elkouss}}, \
  and\ \bibinfo {author} {\bibfnamefont {R.}~\bibnamefont {Hanson}},\ }\href
  {\doibase 10.1126/science.aam9288} {\bibfield  {journal} {\bibinfo  {journal}
  {Science}\ }\textbf {\bibinfo {volume} {362}},\ \bibinfo {pages} {eaam9288}
  (\bibinfo {year} {2018})}\BibitemShut {NoStop}%
\bibitem [{\citenamefont {Awschalom}\ \emph {et~al.}(2021)\citenamefont
  {Awschalom}, \citenamefont {Berggren}, \citenamefont {Bernien}, \citenamefont
  {Bhave}, \citenamefont {Carr}, \citenamefont {Davids}, \citenamefont
  {Economou}, \citenamefont {Englund}, \citenamefont {Faraon}, \citenamefont
  {Fejer}, \citenamefont {Guha}, \citenamefont {Gustafsson}, \citenamefont
  {Hu}, \citenamefont {Jiang}, \citenamefont {Kim}, \citenamefont {Korzh},
  \citenamefont {Kumar}, \citenamefont {Kwiat}, \citenamefont {Lon{\v{c}}ar},
  \citenamefont {Lukin}, \citenamefont {Miller}, \citenamefont {Monroe},
  \citenamefont {Nam}, \citenamefont {Narang}, \citenamefont {Orcutt},
  \citenamefont {Raymer}, \citenamefont {Safavi-Naeini}, \citenamefont
  {Spiropulu}, \citenamefont {Srinivasan}, \citenamefont {Sun}, \citenamefont
  {Vu{\v{c}}kovi{\'c}}, \citenamefont {Waks}, \citenamefont {Walsworth},
  \citenamefont {Weiner},\ and\ \citenamefont {Zhang}}]{Awschalom2021}%
  \BibitemOpen
  \bibfield  {author} {\bibinfo {author} {\bibfnamefont {D.~D.}\ \bibnamefont
  {Awschalom}}, \bibinfo {author} {\bibfnamefont {K.~K.}\ \bibnamefont
  {Berggren}}, \bibinfo {author} {\bibfnamefont {H.}~\bibnamefont {Bernien}},
  \bibinfo {author} {\bibfnamefont {S.}~\bibnamefont {Bhave}}, \bibinfo
  {author} {\bibfnamefont {L.~D.}\ \bibnamefont {Carr}}, \bibinfo {author}
  {\bibfnamefont {P.}~\bibnamefont {Davids}}, \bibinfo {author} {\bibfnamefont
  {S.~E.}\ \bibnamefont {Economou}}, \bibinfo {author} {\bibfnamefont
  {D.}~\bibnamefont {Englund}}, \bibinfo {author} {\bibfnamefont
  {A.}~\bibnamefont {Faraon}}, \bibinfo {author} {\bibfnamefont
  {M.}~\bibnamefont {Fejer}}, \bibinfo {author} {\bibfnamefont
  {S.}~\bibnamefont {Guha}}, \bibinfo {author} {\bibfnamefont {M.~V.}\
  \bibnamefont {Gustafsson}}, \bibinfo {author} {\bibfnamefont
  {E.}~\bibnamefont {Hu}}, \bibinfo {author} {\bibfnamefont {L.}~\bibnamefont
  {Jiang}}, \bibinfo {author} {\bibfnamefont {J.}~\bibnamefont {Kim}}, \bibinfo
  {author} {\bibfnamefont {B.}~\bibnamefont {Korzh}}, \bibinfo {author}
  {\bibfnamefont {P.}~\bibnamefont {Kumar}}, \bibinfo {author} {\bibfnamefont
  {P.~G.}\ \bibnamefont {Kwiat}}, \bibinfo {author} {\bibfnamefont
  {M.}~\bibnamefont {Lon{\v{c}}ar}}, \bibinfo {author} {\bibfnamefont {M.~D.}\
  \bibnamefont {Lukin}}, \bibinfo {author} {\bibfnamefont {D.~A.~B.}\
  \bibnamefont {Miller}}, \bibinfo {author} {\bibfnamefont {C.}~\bibnamefont
  {Monroe}}, \bibinfo {author} {\bibfnamefont {S.~W.}\ \bibnamefont {Nam}},
  \bibinfo {author} {\bibfnamefont {P.}~\bibnamefont {Narang}}, \bibinfo
  {author} {\bibfnamefont {J.~S.}\ \bibnamefont {Orcutt}}, \bibinfo {author}
  {\bibfnamefont {M.~G.}\ \bibnamefont {Raymer}}, \bibinfo {author}
  {\bibfnamefont {A.~H.}\ \bibnamefont {Safavi-Naeini}}, \bibinfo {author}
  {\bibfnamefont {M.}~\bibnamefont {Spiropulu}}, \bibinfo {author}
  {\bibfnamefont {K.}~\bibnamefont {Srinivasan}}, \bibinfo {author}
  {\bibfnamefont {S.}~\bibnamefont {Sun}}, \bibinfo {author} {\bibfnamefont
  {J.}~\bibnamefont {Vu{\v{c}}kovi{\'c}}}, \bibinfo {author} {\bibfnamefont
  {E.}~\bibnamefont {Waks}}, \bibinfo {author} {\bibfnamefont {R.}~\bibnamefont
  {Walsworth}}, \bibinfo {author} {\bibfnamefont {A.~M.}\ \bibnamefont
  {Weiner}}, \ and\ \bibinfo {author} {\bibfnamefont {Z.}~\bibnamefont
  {Zhang}},\ }\href {\doibase 10.1103/PRXQuantum.2.017002} {\bibfield
  {journal} {\bibinfo  {journal} {PRX Quantum}\ }\textbf {\bibinfo {volume}
  {2}},\ \bibinfo {pages} {017002} (\bibinfo {year} {2021})}\BibitemShut
  {NoStop}%
\bibitem [{\citenamefont {Lodahl}\ \emph {et~al.}(2017)\citenamefont {Lodahl},
  \citenamefont {Mahmoodian}, \citenamefont {Stobbe}, \citenamefont
  {Rauschenbeutel}, \citenamefont {Schneeweiss}, \citenamefont {Volz},
  \citenamefont {Pichler},\ and\ \citenamefont {Zoller}}]{Lodahl2017}%
  \BibitemOpen
  \bibfield  {author} {\bibinfo {author} {\bibfnamefont {P.}~\bibnamefont
  {Lodahl}}, \bibinfo {author} {\bibfnamefont {S.}~\bibnamefont {Mahmoodian}},
  \bibinfo {author} {\bibfnamefont {S.}~\bibnamefont {Stobbe}}, \bibinfo
  {author} {\bibfnamefont {A.}~\bibnamefont {Rauschenbeutel}}, \bibinfo
  {author} {\bibfnamefont {P.}~\bibnamefont {Schneeweiss}}, \bibinfo {author}
  {\bibfnamefont {J.}~\bibnamefont {Volz}}, \bibinfo {author} {\bibfnamefont
  {H.}~\bibnamefont {Pichler}}, \ and\ \bibinfo {author} {\bibfnamefont
  {P.}~\bibnamefont {Zoller}},\ }\href {\doibase 10.1038/nature21037}
  {\bibfield  {journal} {\bibinfo  {journal} {Nature}\ }\textbf {\bibinfo
  {volume} {541}},\ \bibinfo {pages} {473} (\bibinfo {year}
  {2017})}\BibitemShut {NoStop}%
\bibitem [{\citenamefont {Kannan}\ \emph {et~al.}(2023)\citenamefont {Kannan},
  \citenamefont {Almanakly}, \citenamefont {Sung}, \citenamefont {Di~Paolo},
  \citenamefont {Rower}, \citenamefont {Braum{\"u}ller}, \citenamefont
  {Melville}, \citenamefont {Niedzielski}, \citenamefont {Karamlou},
  \citenamefont {Serniak}, \citenamefont {Veps{\"a}l{\"a}inen}, \citenamefont
  {Schwartz}, \citenamefont {Yoder}, \citenamefont {Winik}, \citenamefont
  {Wang}, \citenamefont {Orlando}, \citenamefont {Gustavsson}, \citenamefont
  {Grover},\ and\ \citenamefont {Oliver}}]{Kannan2023DirectionalEmission}%
  \BibitemOpen
  \bibfield  {author} {\bibinfo {author} {\bibfnamefont {B.}~\bibnamefont
  {Kannan}}, \bibinfo {author} {\bibfnamefont {A.}~\bibnamefont {Almanakly}},
  \bibinfo {author} {\bibfnamefont {Y.}~\bibnamefont {Sung}}, \bibinfo {author}
  {\bibfnamefont {A.}~\bibnamefont {Di~Paolo}}, \bibinfo {author}
  {\bibfnamefont {D.~A.}\ \bibnamefont {Rower}}, \bibinfo {author}
  {\bibfnamefont {J.}~\bibnamefont {Braum{\"u}ller}}, \bibinfo {author}
  {\bibfnamefont {A.}~\bibnamefont {Melville}}, \bibinfo {author}
  {\bibfnamefont {B.~M.}\ \bibnamefont {Niedzielski}}, \bibinfo {author}
  {\bibfnamefont {A.}~\bibnamefont {Karamlou}}, \bibinfo {author}
  {\bibfnamefont {K.}~\bibnamefont {Serniak}}, \bibinfo {author} {\bibfnamefont
  {A.}~\bibnamefont {Veps{\"a}l{\"a}inen}}, \bibinfo {author} {\bibfnamefont
  {M.~E.}\ \bibnamefont {Schwartz}}, \bibinfo {author} {\bibfnamefont {J.~L.}\
  \bibnamefont {Yoder}}, \bibinfo {author} {\bibfnamefont {R.}~\bibnamefont
  {Winik}}, \bibinfo {author} {\bibfnamefont {J.~I.-J.}\ \bibnamefont {Wang}},
  \bibinfo {author} {\bibfnamefont {T.~P.}\ \bibnamefont {Orlando}}, \bibinfo
  {author} {\bibfnamefont {S.}~\bibnamefont {Gustavsson}}, \bibinfo {author}
  {\bibfnamefont {J.~A.}\ \bibnamefont {Grover}}, \ and\ \bibinfo {author}
  {\bibfnamefont {W.~D.}\ \bibnamefont {Oliver}},\ }\href {\doibase
  10.1038/s41567-022-01869-5} {\bibfield  {journal} {\bibinfo  {journal} {Nat.
  Phys.}\ }\textbf {\bibinfo {volume} {19}},\ \bibinfo {pages} {394} (\bibinfo
  {year} {2023})}\BibitemShut {NoStop}%
\bibitem [{\citenamefont {He}\ and\ \citenamefont
  {Zhang}(2025)}]{PhysRevLett.134.023602}%
  \BibitemOpen
  \bibfield  {author} {\bibinfo {author} {\bibfnamefont {Y.}~\bibnamefont
  {He}}\ and\ \bibinfo {author} {\bibfnamefont {Y.-X.}\ \bibnamefont {Zhang}},\
  }\href {\doibase 10.1103/PhysRevLett.134.023602} {\bibfield  {journal}
  {\bibinfo  {journal} {Phys. Rev. Lett.}\ }\textbf {\bibinfo {volume} {134}},\
  \bibinfo {pages} {023602} (\bibinfo {year} {2025})}\BibitemShut {NoStop}%
\bibitem [{\citenamefont {Cirac}\ \emph {et~al.}(1997)\citenamefont {Cirac},
  \citenamefont {Zoller}, \citenamefont {Kimble},\ and\ \citenamefont
  {Mabuchi}}]{PhysRevLett.78.3221}%
  \BibitemOpen
  \bibfield  {author} {\bibinfo {author} {\bibfnamefont {J.~I.}\ \bibnamefont
  {Cirac}}, \bibinfo {author} {\bibfnamefont {P.}~\bibnamefont {Zoller}},
  \bibinfo {author} {\bibfnamefont {H.~J.}\ \bibnamefont {Kimble}}, \ and\
  \bibinfo {author} {\bibfnamefont {H.}~\bibnamefont {Mabuchi}},\ }\href
  {\doibase 10.1103/PhysRevLett.78.3221} {\bibfield  {journal} {\bibinfo
  {journal} {Phys. Rev. Lett.}\ }\textbf {\bibinfo {volume} {78}},\ \bibinfo
  {pages} {3221} (\bibinfo {year} {1997})}\BibitemShut {NoStop}%
\bibitem [{\citenamefont {Ritter}\ \emph {et~al.}(2012)\citenamefont {Ritter},
  \citenamefont {N{\"o}lleke}, \citenamefont {Hahn}, \citenamefont {Reiserer},
  \citenamefont {Neuzner}, \citenamefont {Uphoff}, \citenamefont {M{\"u}cke},
  \citenamefont {Figueroa}, \citenamefont {Bochmann},\ and\ \citenamefont
  {Rempe}}]{Ritter2012}%
  \BibitemOpen
  \bibfield  {author} {\bibinfo {author} {\bibfnamefont {S.}~\bibnamefont
  {Ritter}}, \bibinfo {author} {\bibfnamefont {C.}~\bibnamefont {N{\"o}lleke}},
  \bibinfo {author} {\bibfnamefont {C.}~\bibnamefont {Hahn}}, \bibinfo {author}
  {\bibfnamefont {A.}~\bibnamefont {Reiserer}}, \bibinfo {author}
  {\bibfnamefont {A.}~\bibnamefont {Neuzner}}, \bibinfo {author} {\bibfnamefont
  {M.}~\bibnamefont {Uphoff}}, \bibinfo {author} {\bibfnamefont
  {M.}~\bibnamefont {M{\"u}cke}}, \bibinfo {author} {\bibfnamefont
  {E.}~\bibnamefont {Figueroa}}, \bibinfo {author} {\bibfnamefont
  {J.}~\bibnamefont {Bochmann}}, \ and\ \bibinfo {author} {\bibfnamefont
  {G.}~\bibnamefont {Rempe}},\ }\href {\doibase 10.1038/nature11023} {\bibfield
   {journal} {\bibinfo  {journal} {Nature}\ }\textbf {\bibinfo {volume}
  {484}},\ \bibinfo {pages} {195} (\bibinfo {year} {2012})}\BibitemShut
  {NoStop}%
\bibitem [{\citenamefont {Axline}\ \emph {et~al.}(2018)\citenamefont {Axline},
  \citenamefont {Burkhart}, \citenamefont {Pfaff}, \citenamefont {Zhang},
  \citenamefont {Chou}, \citenamefont {Campagne-Ibarcq}, \citenamefont
  {Reinhold}, \citenamefont {Frunzio}, \citenamefont {Girvin}, \citenamefont
  {Jiang}, \citenamefont {Devoret},\ and\ \citenamefont
  {Schoelkopf}}]{Axline2018OnDemand}%
  \BibitemOpen
  \bibfield  {author} {\bibinfo {author} {\bibfnamefont {C.~J.}\ \bibnamefont
  {Axline}}, \bibinfo {author} {\bibfnamefont {L.~D.}\ \bibnamefont
  {Burkhart}}, \bibinfo {author} {\bibfnamefont {W.}~\bibnamefont {Pfaff}},
  \bibinfo {author} {\bibfnamefont {M.}~\bibnamefont {Zhang}}, \bibinfo
  {author} {\bibfnamefont {K.}~\bibnamefont {Chou}}, \bibinfo {author}
  {\bibfnamefont {P.}~\bibnamefont {Campagne-Ibarcq}}, \bibinfo {author}
  {\bibfnamefont {P.}~\bibnamefont {Reinhold}}, \bibinfo {author}
  {\bibfnamefont {L.}~\bibnamefont {Frunzio}}, \bibinfo {author} {\bibfnamefont
  {S.~M.}\ \bibnamefont {Girvin}}, \bibinfo {author} {\bibfnamefont
  {L.}~\bibnamefont {Jiang}}, \bibinfo {author} {\bibfnamefont {M.~H.}\
  \bibnamefont {Devoret}}, \ and\ \bibinfo {author} {\bibfnamefont {R.~J.}\
  \bibnamefont {Schoelkopf}},\ }\href {\doibase 10.1038/s41567-018-0115-y}
  {\bibfield  {journal} {\bibinfo  {journal} {Nat. Phys.}\ }\textbf {\bibinfo
  {volume} {14}},\ \bibinfo {pages} {705} (\bibinfo {year} {2018})}\BibitemShut
  {NoStop}%
\bibitem [{\citenamefont {Campagne-Ibarcq}\ \emph {et~al.}(2018)\citenamefont
  {Campagne-Ibarcq}, \citenamefont {Zalys-Geller}, \citenamefont {Narla},
  \citenamefont {Shankar}, \citenamefont {Reinhold}, \citenamefont {Burkhart},
  \citenamefont {Axline}, \citenamefont {Pfaff}, \citenamefont {Frunzio},
  \citenamefont {Schoelkopf},\ and\ \citenamefont
  {Devoret}}]{CampagneIbarcq2018}%
  \BibitemOpen
  \bibfield  {author} {\bibinfo {author} {\bibfnamefont {P.}~\bibnamefont
  {Campagne-Ibarcq}}, \bibinfo {author} {\bibfnamefont {E.}~\bibnamefont
  {Zalys-Geller}}, \bibinfo {author} {\bibfnamefont {A.}~\bibnamefont {Narla}},
  \bibinfo {author} {\bibfnamefont {S.}~\bibnamefont {Shankar}}, \bibinfo
  {author} {\bibfnamefont {P.}~\bibnamefont {Reinhold}}, \bibinfo {author}
  {\bibfnamefont {L.~D.}\ \bibnamefont {Burkhart}}, \bibinfo {author}
  {\bibfnamefont {C.~J.}\ \bibnamefont {Axline}}, \bibinfo {author}
  {\bibfnamefont {W.}~\bibnamefont {Pfaff}}, \bibinfo {author} {\bibfnamefont
  {L.}~\bibnamefont {Frunzio}}, \bibinfo {author} {\bibfnamefont {R.~J.}\
  \bibnamefont {Schoelkopf}}, \ and\ \bibinfo {author} {\bibfnamefont {M.~H.}\
  \bibnamefont {Devoret}},\ }\href {\doibase 10.1103/PhysRevLett.120.200501}
  {\bibfield  {journal} {\bibinfo  {journal} {Phys. Rev. Lett.}\ }\textbf
  {\bibinfo {volume} {120}},\ \bibinfo {pages} {200501} (\bibinfo {year}
  {2018})}\BibitemShut {NoStop}%
\bibitem [{\citenamefont {Kurpiers}\ \emph {et~al.}(2018)\citenamefont
  {Kurpiers}, \citenamefont {Magnard}, \citenamefont {Walter}, \citenamefont
  {Royer}, \citenamefont {Pechal}, \citenamefont {Heinsoo}, \citenamefont
  {Salath{\'e}}, \citenamefont {Akin}, \citenamefont {Storz}, \citenamefont
  {Besse}, \citenamefont {Gasparinetti}, \citenamefont {Blais},\ and\
  \citenamefont {Wallraff}}]{Kurpiers2018}%
  \BibitemOpen
  \bibfield  {author} {\bibinfo {author} {\bibfnamefont {P.}~\bibnamefont
  {Kurpiers}}, \bibinfo {author} {\bibfnamefont {P.}~\bibnamefont {Magnard}},
  \bibinfo {author} {\bibfnamefont {T.}~\bibnamefont {Walter}}, \bibinfo
  {author} {\bibfnamefont {B.}~\bibnamefont {Royer}}, \bibinfo {author}
  {\bibfnamefont {M.}~\bibnamefont {Pechal}}, \bibinfo {author} {\bibfnamefont
  {J.}~\bibnamefont {Heinsoo}}, \bibinfo {author} {\bibfnamefont
  {Y.}~\bibnamefont {Salath{\'e}}}, \bibinfo {author} {\bibfnamefont
  {A.}~\bibnamefont {Akin}}, \bibinfo {author} {\bibfnamefont {S.}~\bibnamefont
  {Storz}}, \bibinfo {author} {\bibfnamefont {J.-C.}\ \bibnamefont {Besse}},
  \bibinfo {author} {\bibfnamefont {S.}~\bibnamefont {Gasparinetti}}, \bibinfo
  {author} {\bibfnamefont {A.}~\bibnamefont {Blais}}, \ and\ \bibinfo {author}
  {\bibfnamefont {A.}~\bibnamefont {Wallraff}},\ }\href {\doibase
  10.1038/s41586-018-0195-y} {\bibfield  {journal} {\bibinfo  {journal}
  {Nature}\ }\textbf {\bibinfo {volume} {558}},\ \bibinfo {pages} {264}
  (\bibinfo {year} {2018})}\BibitemShut {NoStop}%
\bibitem [{\citenamefont {Leung}\ \emph {et~al.}(2019)\citenamefont {Leung},
  \citenamefont {Lu}, \citenamefont {Chakram}, \citenamefont {Naik},
  \citenamefont {Earnest}, \citenamefont {Ma}, \citenamefont {Jacobs},
  \citenamefont {Cleland},\ and\ \citenamefont {Schuster}}]{Leung2019}%
  \BibitemOpen
  \bibfield  {author} {\bibinfo {author} {\bibfnamefont {N.}~\bibnamefont
  {Leung}}, \bibinfo {author} {\bibfnamefont {Y.}~\bibnamefont {Lu}}, \bibinfo
  {author} {\bibfnamefont {S.}~\bibnamefont {Chakram}}, \bibinfo {author}
  {\bibfnamefont {R.~K.}\ \bibnamefont {Naik}}, \bibinfo {author}
  {\bibfnamefont {N.}~\bibnamefont {Earnest}}, \bibinfo {author} {\bibfnamefont
  {R.}~\bibnamefont {Ma}}, \bibinfo {author} {\bibfnamefont {K.}~\bibnamefont
  {Jacobs}}, \bibinfo {author} {\bibfnamefont {A.~N.}\ \bibnamefont {Cleland}},
  \ and\ \bibinfo {author} {\bibfnamefont {D.~I.}\ \bibnamefont {Schuster}},\
  }\href {\doibase 10.1038/s41534-019-0128-0} {\bibfield  {journal} {\bibinfo
  {journal} {npj Quantum Inf.}\ }\textbf {\bibinfo {volume} {5}},\ \bibinfo
  {pages} {18} (\bibinfo {year} {2019})}\BibitemShut {NoStop}%
\bibitem [{\citenamefont {Chang}\ \emph {et~al.}(2020)\citenamefont {Chang},
  \citenamefont {Zhong}, \citenamefont {Bienfait}, \citenamefont {Chou},
  \citenamefont {Conner}, \citenamefont {Dumur}, \citenamefont {Grebel},
  \citenamefont {Peairs}, \citenamefont {Povey}, \citenamefont {Satzinger},\
  and\ \citenamefont {Cleland}}]{PhysRevLett.124.240502}%
  \BibitemOpen
  \bibfield  {author} {\bibinfo {author} {\bibfnamefont {H.-S.}\ \bibnamefont
  {Chang}}, \bibinfo {author} {\bibfnamefont {Y.~P.}\ \bibnamefont {Zhong}},
  \bibinfo {author} {\bibfnamefont {A.}~\bibnamefont {Bienfait}}, \bibinfo
  {author} {\bibfnamefont {M.-H.}\ \bibnamefont {Chou}}, \bibinfo {author}
  {\bibfnamefont {C.~R.}\ \bibnamefont {Conner}}, \bibinfo {author}
  {\bibfnamefont {E.}~\bibnamefont {Dumur}}, \bibinfo {author} {\bibfnamefont
  {J.}~\bibnamefont {Grebel}}, \bibinfo {author} {\bibfnamefont {G.~A.}\
  \bibnamefont {Peairs}}, \bibinfo {author} {\bibfnamefont {R.~G.}\
  \bibnamefont {Povey}}, \bibinfo {author} {\bibfnamefont {K.~J.}\ \bibnamefont
  {Satzinger}}, \ and\ \bibinfo {author} {\bibfnamefont {A.~N.}\ \bibnamefont
  {Cleland}},\ }\href {\doibase 10.1103/PhysRevLett.124.240502} {\bibfield
  {journal} {\bibinfo  {journal} {Phys. Rev. Lett.}\ }\textbf {\bibinfo
  {volume} {124}},\ \bibinfo {pages} {240502} (\bibinfo {year}
  {2020})}\BibitemShut {NoStop}%
\bibitem [{\citenamefont {Magnard}\ \emph {et~al.}(2020)\citenamefont
  {Magnard}, \citenamefont {Storz}, \citenamefont {Kurpiers}, \citenamefont
  {Sch{\"a}r}, \citenamefont {Marxer}, \citenamefont {L{\"u}tolf},
  \citenamefont {Walter}, \citenamefont {Besse}, \citenamefont {Gabureac},
  \citenamefont {Reuer}, \citenamefont {Akin}, \citenamefont {Royer},
  \citenamefont {Blais},\ and\ \citenamefont {Wallraff}}]{Magnard2020}%
  \BibitemOpen
  \bibfield  {author} {\bibinfo {author} {\bibfnamefont {P.}~\bibnamefont
  {Magnard}}, \bibinfo {author} {\bibfnamefont {S.}~\bibnamefont {Storz}},
  \bibinfo {author} {\bibfnamefont {P.}~\bibnamefont {Kurpiers}}, \bibinfo
  {author} {\bibfnamefont {J.}~\bibnamefont {Sch{\"a}r}}, \bibinfo {author}
  {\bibfnamefont {F.}~\bibnamefont {Marxer}}, \bibinfo {author} {\bibfnamefont
  {J.}~\bibnamefont {L{\"u}tolf}}, \bibinfo {author} {\bibfnamefont
  {T.}~\bibnamefont {Walter}}, \bibinfo {author} {\bibfnamefont {J.-C.}\
  \bibnamefont {Besse}}, \bibinfo {author} {\bibfnamefont {M.}~\bibnamefont
  {Gabureac}}, \bibinfo {author} {\bibfnamefont {K.}~\bibnamefont {Reuer}},
  \bibinfo {author} {\bibfnamefont {A.}~\bibnamefont {Akin}}, \bibinfo {author}
  {\bibfnamefont {B.}~\bibnamefont {Royer}}, \bibinfo {author} {\bibfnamefont
  {A.}~\bibnamefont {Blais}}, \ and\ \bibinfo {author} {\bibfnamefont
  {A.}~\bibnamefont {Wallraff}},\ }\href {\doibase
  10.1103/PhysRevLett.125.260502} {\bibfield  {journal} {\bibinfo  {journal}
  {Phys. Rev. Lett.}\ }\textbf {\bibinfo {volume} {125}},\ \bibinfo {pages}
  {260502} (\bibinfo {year} {2020})}\BibitemShut {NoStop}%
\bibitem [{\citenamefont {Zhong}\ \emph {et~al.}(2021)\citenamefont {Zhong},
  \citenamefont {Chang}, \citenamefont {Bienfait}, \citenamefont {Dumur},
  \citenamefont {Chou}, \citenamefont {Conner}, \citenamefont {Grebel},
  \citenamefont {Povey}, \citenamefont {Yan}, \citenamefont {Schuster},\ and\
  \citenamefont {Cleland}}]{Zhong2021}%
  \BibitemOpen
  \bibfield  {author} {\bibinfo {author} {\bibfnamefont {Y.}~\bibnamefont
  {Zhong}}, \bibinfo {author} {\bibfnamefont {H.-S.}\ \bibnamefont {Chang}},
  \bibinfo {author} {\bibfnamefont {A.}~\bibnamefont {Bienfait}}, \bibinfo
  {author} {\bibfnamefont {{\'E}.}~\bibnamefont {Dumur}}, \bibinfo {author}
  {\bibfnamefont {M.-H.}\ \bibnamefont {Chou}}, \bibinfo {author}
  {\bibfnamefont {C.~R.}\ \bibnamefont {Conner}}, \bibinfo {author}
  {\bibfnamefont {J.}~\bibnamefont {Grebel}}, \bibinfo {author} {\bibfnamefont
  {R.~G.}\ \bibnamefont {Povey}}, \bibinfo {author} {\bibfnamefont
  {H.}~\bibnamefont {Yan}}, \bibinfo {author} {\bibfnamefont {D.~I.}\
  \bibnamefont {Schuster}}, \ and\ \bibinfo {author} {\bibfnamefont {A.~N.}\
  \bibnamefont {Cleland}},\ }\href {\doibase 10.1038/s41586-021-03288-7}
  {\bibfield  {journal} {\bibinfo  {journal} {Nature}\ }\textbf {\bibinfo
  {volume} {590}},\ \bibinfo {pages} {571} (\bibinfo {year}
  {2021})}\BibitemShut {NoStop}%
\bibitem [{\citenamefont {Burkhart}\ \emph {et~al.}(2021)\citenamefont
  {Burkhart}, \citenamefont {Teoh}, \citenamefont {Zhang}, \citenamefont
  {Axline}, \citenamefont {Frunzio}, \citenamefont {Devoret}, \citenamefont
  {Jiang}, \citenamefont {Girvin},\ and\ \citenamefont
  {Schoelkopf}}]{Burkhart2021}%
  \BibitemOpen
  \bibfield  {author} {\bibinfo {author} {\bibfnamefont {L.~D.}\ \bibnamefont
  {Burkhart}}, \bibinfo {author} {\bibfnamefont {J.~D.}\ \bibnamefont {Teoh}},
  \bibinfo {author} {\bibfnamefont {Y.}~\bibnamefont {Zhang}}, \bibinfo
  {author} {\bibfnamefont {C.~J.}\ \bibnamefont {Axline}}, \bibinfo {author}
  {\bibfnamefont {L.}~\bibnamefont {Frunzio}}, \bibinfo {author} {\bibfnamefont
  {M.~H.}\ \bibnamefont {Devoret}}, \bibinfo {author} {\bibfnamefont
  {L.}~\bibnamefont {Jiang}}, \bibinfo {author} {\bibfnamefont {S.~M.}\
  \bibnamefont {Girvin}}, \ and\ \bibinfo {author} {\bibfnamefont {R.~J.}\
  \bibnamefont {Schoelkopf}},\ }\href {\doibase 10.1103/PRXQuantum.2.030321}
  {\bibfield  {journal} {\bibinfo  {journal} {PRX Quantum}\ }\textbf {\bibinfo
  {volume} {2}},\ \bibinfo {pages} {030321} (\bibinfo {year}
  {2021})}\BibitemShut {NoStop}%
\bibitem [{\citenamefont {Grebel}\ \emph {et~al.}(2024)\citenamefont {Grebel},
  \citenamefont {Yan}, \citenamefont {Chou}, \citenamefont {Andersson},
  \citenamefont {Conner}, \citenamefont {Joshi}, \citenamefont {Miller},
  \citenamefont {Povey}, \citenamefont {Qiao}, \citenamefont {Wu},\ and\
  \citenamefont {Cleland}}]{PhysRevLett.132.047001}%
  \BibitemOpen
  \bibfield  {author} {\bibinfo {author} {\bibfnamefont {J.}~\bibnamefont
  {Grebel}}, \bibinfo {author} {\bibfnamefont {H.}~\bibnamefont {Yan}},
  \bibinfo {author} {\bibfnamefont {M.-H.}\ \bibnamefont {Chou}}, \bibinfo
  {author} {\bibfnamefont {G.}~\bibnamefont {Andersson}}, \bibinfo {author}
  {\bibfnamefont {C.~R.}\ \bibnamefont {Conner}}, \bibinfo {author}
  {\bibfnamefont {Y.~J.}\ \bibnamefont {Joshi}}, \bibinfo {author}
  {\bibfnamefont {J.~M.}\ \bibnamefont {Miller}}, \bibinfo {author}
  {\bibfnamefont {R.~G.}\ \bibnamefont {Povey}}, \bibinfo {author}
  {\bibfnamefont {H.}~\bibnamefont {Qiao}}, \bibinfo {author} {\bibfnamefont
  {X.}~\bibnamefont {Wu}}, \ and\ \bibinfo {author} {\bibfnamefont {A.~N.}\
  \bibnamefont {Cleland}},\ }\href {\doibase 10.1103/PhysRevLett.132.047001}
  {\bibfield  {journal} {\bibinfo  {journal} {Phys. Rev. Lett.}\ }\textbf
  {\bibinfo {volume} {132}},\ \bibinfo {pages} {047001} (\bibinfo {year}
  {2024})}\BibitemShut {NoStop}%
\bibitem [{\citenamefont {Gardiner}(1993)}]{PhysRevLett.70.2269}%
  \BibitemOpen
  \bibfield  {author} {\bibinfo {author} {\bibfnamefont {C.~W.}\ \bibnamefont
  {Gardiner}},\ }\href {\doibase 10.1103/PhysRevLett.70.2269} {\bibfield
  {journal} {\bibinfo  {journal} {Phys. Rev. Lett.}\ }\textbf {\bibinfo
  {volume} {70}},\ \bibinfo {pages} {2269} (\bibinfo {year}
  {1993})}\BibitemShut {NoStop}%
\bibitem [{\citenamefont {Carmichael}(1993)}]{PhysRevLett.70.2273}%
  \BibitemOpen
  \bibfield  {author} {\bibinfo {author} {\bibfnamefont {H.~J.}\ \bibnamefont
  {Carmichael}},\ }\href {\doibase 10.1103/PhysRevLett.70.2273} {\bibfield
  {journal} {\bibinfo  {journal} {Phys. Rev. Lett.}\ }\textbf {\bibinfo
  {volume} {70}},\ \bibinfo {pages} {2273} (\bibinfo {year}
  {1993})}\BibitemShut {NoStop}%
\bibitem [{\citenamefont {Ramos}\ \emph {et~al.}(2016)\citenamefont {Ramos},
  \citenamefont {Vermersch}, \citenamefont {Hauke}, \citenamefont {Pichler},\
  and\ \citenamefont {Zoller}}]{PhysRevA.93.062104}%
  \BibitemOpen
  \bibfield  {author} {\bibinfo {author} {\bibfnamefont {T.}~\bibnamefont
  {Ramos}}, \bibinfo {author} {\bibfnamefont {B.}~\bibnamefont {Vermersch}},
  \bibinfo {author} {\bibfnamefont {P.}~\bibnamefont {Hauke}}, \bibinfo
  {author} {\bibfnamefont {H.}~\bibnamefont {Pichler}}, \ and\ \bibinfo
  {author} {\bibfnamefont {P.}~\bibnamefont {Zoller}},\ }\href {\doibase
  10.1103/PhysRevA.93.062104} {\bibfield  {journal} {\bibinfo  {journal} {Phys.
  Rev. A}\ }\textbf {\bibinfo {volume} {93}},\ \bibinfo {pages} {062104}
  (\bibinfo {year} {2016})}\BibitemShut {NoStop}%
\bibitem [{\citenamefont {Gu}\ \emph {et~al.}(2006)\citenamefont {Gu},
  \citenamefont {Parkins},\ and\ \citenamefont
  {Carmichael}}]{PhysRevA.73.043813}%
  \BibitemOpen
  \bibfield  {author} {\bibinfo {author} {\bibfnamefont {M.}~\bibnamefont
  {Gu}}, \bibinfo {author} {\bibfnamefont {A.~S.}\ \bibnamefont {Parkins}}, \
  and\ \bibinfo {author} {\bibfnamefont {H.~J.}\ \bibnamefont {Carmichael}},\
  }\href {\doibase 10.1103/PhysRevA.73.043813} {\bibfield  {journal} {\bibinfo
  {journal} {Phys. Rev. A}\ }\textbf {\bibinfo {volume} {73}},\ \bibinfo
  {pages} {043813} (\bibinfo {year} {2006})}\BibitemShut {NoStop}%
\bibitem [{\citenamefont {Stannigel}\ \emph {et~al.}(2012)\citenamefont
  {Stannigel}, \citenamefont {Rabl},\ and\ \citenamefont
  {Zoller}}]{Stannigel2012}%
  \BibitemOpen
  \bibfield  {author} {\bibinfo {author} {\bibfnamefont {K.}~\bibnamefont
  {Stannigel}}, \bibinfo {author} {\bibfnamefont {P.}~\bibnamefont {Rabl}}, \
  and\ \bibinfo {author} {\bibfnamefont {P.}~\bibnamefont {Zoller}},\ }\href
  {\doibase 10.1088/1367-2630/14/6/063014} {\bibfield  {journal} {\bibinfo
  {journal} {New J. Phys.}\ }\textbf {\bibinfo {volume} {14}},\ \bibinfo
  {pages} {063014} (\bibinfo {year} {2012})}\BibitemShut {NoStop}%
\bibitem [{\citenamefont {Ramos}\ \emph {et~al.}(2014)\citenamefont {Ramos},
  \citenamefont {Pichler}, \citenamefont {Daley},\ and\ \citenamefont
  {Zoller}}]{PhysRevLett.113.237203}%
  \BibitemOpen
  \bibfield  {author} {\bibinfo {author} {\bibfnamefont {T.}~\bibnamefont
  {Ramos}}, \bibinfo {author} {\bibfnamefont {H.}~\bibnamefont {Pichler}},
  \bibinfo {author} {\bibfnamefont {A.~J.}\ \bibnamefont {Daley}}, \ and\
  \bibinfo {author} {\bibfnamefont {P.}~\bibnamefont {Zoller}},\ }\href
  {\doibase 10.1103/PhysRevLett.113.237203} {\bibfield  {journal} {\bibinfo
  {journal} {Phys. Rev. Lett.}\ }\textbf {\bibinfo {volume} {113}},\ \bibinfo
  {pages} {237203} (\bibinfo {year} {2014})}\BibitemShut {NoStop}%
\bibitem [{\citenamefont {Pichler}\ \emph {et~al.}(2015)\citenamefont
  {Pichler}, \citenamefont {Ramos}, \citenamefont {Daley},\ and\ \citenamefont
  {Zoller}}]{Pichler2015}%
  \BibitemOpen
  \bibfield  {author} {\bibinfo {author} {\bibfnamefont {H.}~\bibnamefont
  {Pichler}}, \bibinfo {author} {\bibfnamefont {T.}~\bibnamefont {Ramos}},
  \bibinfo {author} {\bibfnamefont {A.~J.}\ \bibnamefont {Daley}}, \ and\
  \bibinfo {author} {\bibfnamefont {P.}~\bibnamefont {Zoller}},\ }\href
  {\doibase 10.1103/PhysRevA.91.042116} {\bibfield  {journal} {\bibinfo
  {journal} {Phys. Rev. A}\ }\textbf {\bibinfo {volume} {91}},\ \bibinfo
  {pages} {042116} (\bibinfo {year} {2015})}\BibitemShut {NoStop}%
\bibitem [{\citenamefont {Zhou}\ \emph {et~al.}(2021)\citenamefont {Zhou},
  \citenamefont {Liu}, \citenamefont {Tan},\ and\ \citenamefont
  {Li}}]{PhysRevA.104.022402}%
  \BibitemOpen
  \bibfield  {author} {\bibinfo {author} {\bibfnamefont {B.-y.}\ \bibnamefont
  {Zhou}}, \bibinfo {author} {\bibfnamefont {Y.}~\bibnamefont {Liu}}, \bibinfo
  {author} {\bibfnamefont {H.}~\bibnamefont {Tan}}, \ and\ \bibinfo {author}
  {\bibfnamefont {G.-x.}\ \bibnamefont {Li}},\ }\href {\doibase
  10.1103/PhysRevA.104.022402} {\bibfield  {journal} {\bibinfo  {journal}
  {Phys. Rev. A}\ }\textbf {\bibinfo {volume} {104}},\ \bibinfo {pages}
  {022402} (\bibinfo {year} {2021})}\BibitemShut {NoStop}%
\bibitem [{\citenamefont {Motzoi}\ \emph {et~al.}(2016)\citenamefont {Motzoi},
  \citenamefont {Halperin}, \citenamefont {Wang}, \citenamefont {Whaley},\ and\
  \citenamefont {Schirmer}}]{PhysRevA.94.032313}%
  \BibitemOpen
  \bibfield  {author} {\bibinfo {author} {\bibfnamefont {F.}~\bibnamefont
  {Motzoi}}, \bibinfo {author} {\bibfnamefont {E.}~\bibnamefont {Halperin}},
  \bibinfo {author} {\bibfnamefont {X.}~\bibnamefont {Wang}}, \bibinfo {author}
  {\bibfnamefont {K.~B.}\ \bibnamefont {Whaley}}, \ and\ \bibinfo {author}
  {\bibfnamefont {S.}~\bibnamefont {Schirmer}},\ }\href {\doibase
  10.1103/PhysRevA.94.032313} {\bibfield  {journal} {\bibinfo  {journal} {Phys.
  Rev. A}\ }\textbf {\bibinfo {volume} {94}},\ \bibinfo {pages} {032313}
  (\bibinfo {year} {2016})}\BibitemShut {NoStop}%
\bibitem [{\citenamefont {Irfan}\ \emph {et~al.}(2024)\citenamefont {Irfan},
  \citenamefont {Yao}, \citenamefont {Lingenfelter}, \citenamefont {Cao},
  \citenamefont {Clerk},\ and\ \citenamefont
  {Pfaff}}]{PhysRevResearch.6.033212}%
  \BibitemOpen
  \bibfield  {author} {\bibinfo {author} {\bibfnamefont {A.}~\bibnamefont
  {Irfan}}, \bibinfo {author} {\bibfnamefont {M.}~\bibnamefont {Yao}}, \bibinfo
  {author} {\bibfnamefont {A.}~\bibnamefont {Lingenfelter}}, \bibinfo {author}
  {\bibfnamefont {X.}~\bibnamefont {Cao}}, \bibinfo {author} {\bibfnamefont
  {A.~A.}\ \bibnamefont {Clerk}}, \ and\ \bibinfo {author} {\bibfnamefont
  {W.}~\bibnamefont {Pfaff}},\ }\href {\doibase
  10.1103/PhysRevResearch.6.033212} {\bibfield  {journal} {\bibinfo  {journal}
  {Phys. Rev. Research}\ }\textbf {\bibinfo {volume} {6}},\ \bibinfo {pages}
  {033212} (\bibinfo {year} {2024})}\BibitemShut {NoStop}%
\bibitem [{\citenamefont {Irfan}\ \emph {et~al.}(2026)\citenamefont {Irfan},
  \citenamefont {Singirikonda}, \citenamefont {Yao}, \citenamefont
  {Lingenfelter}, \citenamefont {Mollenhauer}, \citenamefont {Cao},
  \citenamefont {Clerk},\ and\ \citenamefont {Pfaff}}]{z6zz-vw5q}%
  \BibitemOpen
  \bibfield  {author} {\bibinfo {author} {\bibfnamefont {A.}~\bibnamefont
  {Irfan}}, \bibinfo {author} {\bibfnamefont {K.}~\bibnamefont {Singirikonda}},
  \bibinfo {author} {\bibfnamefont {M.}~\bibnamefont {Yao}}, \bibinfo {author}
  {\bibfnamefont {A.}~\bibnamefont {Lingenfelter}}, \bibinfo {author}
  {\bibfnamefont {M.}~\bibnamefont {Mollenhauer}}, \bibinfo {author}
  {\bibfnamefont {X.}~\bibnamefont {Cao}}, \bibinfo {author} {\bibfnamefont
  {A.~A.}\ \bibnamefont {Clerk}}, \ and\ \bibinfo {author} {\bibfnamefont
  {W.}~\bibnamefont {Pfaff}},\ }\href {\doibase 10.1103/z6zz-vw5q} {\bibfield
  {journal} {\bibinfo  {journal} {Phys. Rev. X}\ }\textbf {\bibinfo {volume}
  {16}},\ \bibinfo {pages} {031004} (\bibinfo {year} {2026})}\BibitemShut
  {NoStop}%
\bibitem [{\citenamefont {Xiang}\ \emph {et~al.}(2017)\citenamefont {Xiang},
  \citenamefont {Zhang}, \citenamefont {Jiang},\ and\ \citenamefont
  {Rabl}}]{PhysRevX.7.011035}%
  \BibitemOpen
  \bibfield  {author} {\bibinfo {author} {\bibfnamefont {Z.-L.}\ \bibnamefont
  {Xiang}}, \bibinfo {author} {\bibfnamefont {M.}~\bibnamefont {Zhang}},
  \bibinfo {author} {\bibfnamefont {L.}~\bibnamefont {Jiang}}, \ and\ \bibinfo
  {author} {\bibfnamefont {P.}~\bibnamefont {Rabl}},\ }\href {\doibase
  10.1103/PhysRevX.7.011035} {\bibfield  {journal} {\bibinfo  {journal} {Phys.
  Rev. X}\ }\textbf {\bibinfo {volume} {7}},\ \bibinfo {pages} {011035}
  (\bibinfo {year} {2017})}\BibitemShut {NoStop}%
\bibitem [{\citenamefont {Delteil}\ \emph {et~al.}(2017)\citenamefont
  {Delteil}, \citenamefont {Sun}, \citenamefont {F{\"a}lt},\ and\ \citenamefont
  {Imamoglu}}]{PhysRevLett.118.177401}%
  \BibitemOpen
  \bibfield  {author} {\bibinfo {author} {\bibfnamefont {A.}~\bibnamefont
  {Delteil}}, \bibinfo {author} {\bibfnamefont {Z.}~\bibnamefont {Sun}},
  \bibinfo {author} {\bibfnamefont {S.}~\bibnamefont {F{\"a}lt}}, \ and\
  \bibinfo {author} {\bibfnamefont {A.}~\bibnamefont {Imamoglu}},\ }\href
  {\doibase 10.1103/PhysRevLett.118.177401} {\bibfield  {journal} {\bibinfo
  {journal} {Phys. Rev. Lett.}\ }\textbf {\bibinfo {volume} {118}},\ \bibinfo
  {pages} {177401} (\bibinfo {year} {2017})}\BibitemShut {NoStop}%
\bibitem [{\citenamefont {Vermersch}\ \emph {et~al.}(2017)\citenamefont
  {Vermersch}, \citenamefont {Guimond}, \citenamefont {Pichler},\ and\
  \citenamefont {Zoller}}]{PhysRevLett.118.133601}%
  \BibitemOpen
  \bibfield  {author} {\bibinfo {author} {\bibfnamefont {B.}~\bibnamefont
  {Vermersch}}, \bibinfo {author} {\bibfnamefont {P.-O.}\ \bibnamefont
  {Guimond}}, \bibinfo {author} {\bibfnamefont {H.}~\bibnamefont {Pichler}}, \
  and\ \bibinfo {author} {\bibfnamefont {P.}~\bibnamefont {Zoller}},\ }\href
  {\doibase 10.1103/PhysRevLett.118.133601} {\bibfield  {journal} {\bibinfo
  {journal} {Phys. Rev. Lett.}\ }\textbf {\bibinfo {volume} {118}},\ \bibinfo
  {pages} {133601} (\bibinfo {year} {2017})}\BibitemShut {NoStop}%
\bibitem [{\citenamefont {Ai}\ \emph {et~al.}(2022)\citenamefont {Ai},
  \citenamefont {Fang}, \citenamefont {Feng}, \citenamefont {Peng},\ and\
  \citenamefont {Xiang}}]{PhysRevApplied.17.054021}%
  \BibitemOpen
  \bibfield  {author} {\bibinfo {author} {\bibfnamefont {H.}~\bibnamefont
  {Ai}}, \bibinfo {author} {\bibfnamefont {Y.-Y.}\ \bibnamefont {Fang}},
  \bibinfo {author} {\bibfnamefont {C.-R.}\ \bibnamefont {Feng}}, \bibinfo
  {author} {\bibfnamefont {Z.}~\bibnamefont {Peng}}, \ and\ \bibinfo {author}
  {\bibfnamefont {Z.-L.}\ \bibnamefont {Xiang}},\ }\href {\doibase
  10.1103/PhysRevApplied.17.054021} {\bibfield  {journal} {\bibinfo  {journal}
  {Phys. Rev. Appl.}\ }\textbf {\bibinfo {volume} {17}},\ \bibinfo {pages}
  {054021} (\bibinfo {year} {2022})}\BibitemShut {NoStop}%
\bibitem [{\citenamefont {Zhao}\ \emph {et~al.}(2023)\citenamefont {Zhao},
  \citenamefont {Yang}, \citenamefont {Wang}, \citenamefont {Yan},
  \citenamefont {Li}, \citenamefont {Wang},\ and\ \citenamefont
  {Zhou}}]{PhysRevA.108.043703}%
  \BibitemOpen
  \bibfield  {author} {\bibinfo {author} {\bibfnamefont {C.}~\bibnamefont
  {Zhao}}, \bibinfo {author} {\bibfnamefont {Z.}~\bibnamefont {Yang}}, \bibinfo
  {author} {\bibfnamefont {D.}~\bibnamefont {Wang}}, \bibinfo {author}
  {\bibfnamefont {Y.}~\bibnamefont {Yan}}, \bibinfo {author} {\bibfnamefont
  {C.}~\bibnamefont {Li}}, \bibinfo {author} {\bibfnamefont {Z.}~\bibnamefont
  {Wang}}, \ and\ \bibinfo {author} {\bibfnamefont {L.}~\bibnamefont {Zhou}},\
  }\href {\doibase 10.1103/PhysRevA.108.043703} {\bibfield  {journal} {\bibinfo
   {journal} {Phys. Rev. A}\ }\textbf {\bibinfo {volume} {108}},\ \bibinfo
  {pages} {043703} (\bibinfo {year} {2023})}\BibitemShut {NoStop}%
\bibitem [{\citenamefont {Wang}\ \emph {et~al.}(2026)\citenamefont {Wang},
  \citenamefont {Zhao}, \citenamefont {Hao-Ai}, \citenamefont {Cheng},\ and\
  \citenamefont {Liu}}]{7gr4-nk6m}%
  \BibitemOpen
  \bibfield  {author} {\bibinfo {author} {\bibfnamefont {D.-W.}\ \bibnamefont
  {Wang}}, \bibinfo {author} {\bibfnamefont {C.}~\bibnamefont {Zhao}}, \bibinfo
  {author} {\bibnamefont {Hao-Ai}}, \bibinfo {author} {\bibfnamefont
  {W.}~\bibnamefont {Cheng}}, \ and\ \bibinfo {author} {\bibfnamefont {Y.-x.}\
  \bibnamefont {Liu}},\ }\href {\doibase 10.1103/7gr4-nk6m} {\bibfield
  {journal} {\bibinfo  {journal} {Phys. Rev. A}\ }\textbf {\bibinfo {volume}
  {113}},\ \bibinfo {pages} {042437} (\bibinfo {year} {2026})}\BibitemShut
  {NoStop}%
\bibitem [{\citenamefont {Xiang}\ \emph {et~al.}(2023)\citenamefont {Xiang},
  \citenamefont {Olivares}, \citenamefont {Garc\'{\i}a-Ripoll},\ and\
  \citenamefont {Rabl}}]{PhysRevLett.130.050801}%
  \BibitemOpen
  \bibfield  {author} {\bibinfo {author} {\bibfnamefont {Z.-L.}\ \bibnamefont
  {Xiang}}, \bibinfo {author} {\bibfnamefont {D.~G.}\ \bibnamefont {Olivares}},
  \bibinfo {author} {\bibfnamefont {J.~J.}\ \bibnamefont {Garc\'{\i}a-Ripoll}},
  \ and\ \bibinfo {author} {\bibfnamefont {P.}~\bibnamefont {Rabl}},\ }\href
  {\doibase 10.1103/PhysRevLett.130.050801} {\bibfield  {journal} {\bibinfo
  {journal} {Phys. Rev. Lett.}\ }\textbf {\bibinfo {volume} {130}},\ \bibinfo
  {pages} {050801} (\bibinfo {year} {2023})}\BibitemShut {NoStop}%
\bibitem [{\citenamefont {Vitanov}\ \emph {et~al.}(2017)\citenamefont
  {Vitanov}, \citenamefont {Rangelov}, \citenamefont {Shore},\ and\
  \citenamefont {Bergmann}}]{RevModPhys.89.015006}%
  \BibitemOpen
  \bibfield  {author} {\bibinfo {author} {\bibfnamefont {N.~V.}\ \bibnamefont
  {Vitanov}}, \bibinfo {author} {\bibfnamefont {A.~A.}\ \bibnamefont
  {Rangelov}}, \bibinfo {author} {\bibfnamefont {B.~W.}\ \bibnamefont {Shore}},
  \ and\ \bibinfo {author} {\bibfnamefont {K.}~\bibnamefont {Bergmann}},\
  }\href {\doibase 10.1103/RevModPhys.89.015006} {\bibfield  {journal}
  {\bibinfo  {journal} {Rev. Mod. Phys.}\ }\textbf {\bibinfo {volume} {89}},\
  \bibinfo {pages} {015006} (\bibinfo {year} {2017})}\BibitemShut {NoStop}%
\bibitem [{\citenamefont {Shore}(2017)}]{Shore:17}%
  \BibitemOpen
  \bibfield  {author} {\bibinfo {author} {\bibfnamefont {B.~W.}\ \bibnamefont
  {Shore}},\ }\href {\doibase 10.1364/AOP.9.000563} {\bibfield  {journal}
  {\bibinfo  {journal} {Adv. Opt. Photon.}\ }\textbf {\bibinfo {volume} {9}},\
  \bibinfo {pages} {563} (\bibinfo {year} {2017})}\BibitemShut {NoStop}%
\bibitem [{\citenamefont {Holzinger}\ \emph {et~al.}(2022)\citenamefont
  {Holzinger}, \citenamefont {Guti\'errez-J\'auregui}, \citenamefont
  {H\"onigl-Decrinis}, \citenamefont {Kirchmair}, \citenamefont
  {Asenjo-Garcia},\ and\ \citenamefont {Ritsch}}]{PhysRevLett.129.253601}%
  \BibitemOpen
  \bibfield  {author} {\bibinfo {author} {\bibfnamefont {R.}~\bibnamefont
  {Holzinger}}, \bibinfo {author} {\bibfnamefont {R.}~\bibnamefont
  {Guti\'errez-J\'auregui}}, \bibinfo {author} {\bibfnamefont {T.}~\bibnamefont
  {H\"onigl-Decrinis}}, \bibinfo {author} {\bibfnamefont {G.}~\bibnamefont
  {Kirchmair}}, \bibinfo {author} {\bibfnamefont {A.}~\bibnamefont
  {Asenjo-Garcia}}, \ and\ \bibinfo {author} {\bibfnamefont {H.}~\bibnamefont
  {Ritsch}},\ }\href {\doibase 10.1103/PhysRevLett.129.253601} {\bibfield
  {journal} {\bibinfo  {journal} {Phys. Rev. Lett.}\ }\textbf {\bibinfo
  {volume} {129}},\ \bibinfo {pages} {253601} (\bibinfo {year}
  {2022})}\BibitemShut {NoStop}%
\bibitem [{\citenamefont {Shah}\ \emph {et~al.}(2024)\citenamefont {Shah},
  \citenamefont {Yang}, \citenamefont {Joshi},\ and\ \citenamefont
  {Mirhosseini}}]{PRXQuantum.5.030346}%
  \BibitemOpen
  \bibfield  {author} {\bibinfo {author} {\bibfnamefont {P.~S.}\ \bibnamefont
  {Shah}}, \bibinfo {author} {\bibfnamefont {F.}~\bibnamefont {Yang}}, \bibinfo
  {author} {\bibfnamefont {C.}~\bibnamefont {Joshi}}, \ and\ \bibinfo {author}
  {\bibfnamefont {M.}~\bibnamefont {Mirhosseini}},\ }\href {\doibase
  10.1103/PRXQuantum.5.030346} {\bibfield  {journal} {\bibinfo  {journal} {PRX
  Quantum}\ }\textbf {\bibinfo {volume} {5}},\ \bibinfo {pages} {030346}
  (\bibinfo {year} {2024})}\BibitemShut {NoStop}%
\bibitem [{\citenamefont {Wang}\ and\ \citenamefont
  {Clerk}(2012)}]{PhysRevLett.108.153603}%
  \BibitemOpen
  \bibfield  {author} {\bibinfo {author} {\bibfnamefont {Y.-D.}\ \bibnamefont
  {Wang}}\ and\ \bibinfo {author} {\bibfnamefont {A.~A.}\ \bibnamefont
  {Clerk}},\ }\href {\doibase 10.1103/PhysRevLett.108.153603} {\bibfield
  {journal} {\bibinfo  {journal} {Phys. Rev. Lett.}\ }\textbf {\bibinfo
  {volume} {108}},\ \bibinfo {pages} {153603} (\bibinfo {year}
  {2012})}\BibitemShut {NoStop}%
\bibitem [{\citenamefont {Tian}(2012)}]{PhysRevLett.108.153604}%
  \BibitemOpen
  \bibfield  {author} {\bibinfo {author} {\bibfnamefont {L.}~\bibnamefont
  {Tian}},\ }\href {\doibase 10.1103/PhysRevLett.108.153604} {\bibfield
  {journal} {\bibinfo  {journal} {Phys. Rev. Lett.}\ }\textbf {\bibinfo
  {volume} {108}},\ \bibinfo {pages} {153604} (\bibinfo {year}
  {2012})}\BibitemShut {NoStop}%
\bibitem [{\citenamefont {Qi}\ and\ \citenamefont
  {Jing}(2022)}]{PhysRevA.105.053710}%
  \BibitemOpen
  \bibfield  {author} {\bibinfo {author} {\bibfnamefont {S.-f.}\ \bibnamefont
  {Qi}}\ and\ \bibinfo {author} {\bibfnamefont {J.}~\bibnamefont {Jing}},\
  }\href {\doibase 10.1103/PhysRevA.105.053710} {\bibfield  {journal} {\bibinfo
   {journal} {Phys. Rev. A}\ }\textbf {\bibinfo {volume} {105}},\ \bibinfo
  {pages} {053710} (\bibinfo {year} {2022})}\BibitemShut {NoStop}%
\bibitem [{\citenamefont {Reilly}\ \emph {et~al.}(2022)\citenamefont {Reilly},
  \citenamefont {J{\"a}ger}, \citenamefont {Cooper},\ and\ \citenamefont
  {Holland}}]{PhysRevA.106.023703}%
  \BibitemOpen
  \bibfield  {author} {\bibinfo {author} {\bibfnamefont {J.~T.}\ \bibnamefont
  {Reilly}}, \bibinfo {author} {\bibfnamefont {S.~B.}\ \bibnamefont
  {J{\"a}ger}}, \bibinfo {author} {\bibfnamefont {J.}~\bibnamefont {Cooper}}, \
  and\ \bibinfo {author} {\bibfnamefont {M.~J.}\ \bibnamefont {Holland}},\
  }\href {\doibase 10.1103/PhysRevA.106.023703} {\bibfield  {journal} {\bibinfo
   {journal} {Phys. Rev. A}\ }\textbf {\bibinfo {volume} {106}},\ \bibinfo
  {pages} {023703} (\bibinfo {year} {2022})}\BibitemShut {NoStop}%
\bibitem [{\citenamefont {Bergmann}\ \emph {et~al.}(2019)\citenamefont
  {Bergmann}, \citenamefont {N{\"a}gerl}, \citenamefont {Panda}, \citenamefont
  {Gabrielse}, \citenamefont {Miloglyadov}, \citenamefont {Quack},
  \citenamefont {Seyfang}, \citenamefont {Wichmann}, \citenamefont {Ospelkaus},
  \citenamefont {Kuhn}, \citenamefont {Longhi}, \citenamefont {Szameit},
  \citenamefont {Pirro}, \citenamefont {Hillebrands}, \citenamefont {Zhu},
  \citenamefont {Zhu}, \citenamefont {Drewsen}, \citenamefont {Hensinger},
  \citenamefont {Weidt}, \citenamefont {Halfmann}, \citenamefont {Wang},
  \citenamefont {Paraoanu}, \citenamefont {Vitanov}, \citenamefont {Mompart},
  \citenamefont {Busch}, \citenamefont {Barnum}, \citenamefont {Grimes},
  \citenamefont {Field}, \citenamefont {Raizen}, \citenamefont {Narevicius},
  \citenamefont {Auzinsh}, \citenamefont {Budker}, \citenamefont {P{\'a}lffy},\
  and\ \citenamefont {Keitel}}]{Bergmann_2019}%
  \BibitemOpen
  \bibfield  {author} {\bibinfo {author} {\bibfnamefont {K.}~\bibnamefont
  {Bergmann}}, \bibinfo {author} {\bibfnamefont {H.-C.}\ \bibnamefont
  {N{\"a}gerl}}, \bibinfo {author} {\bibfnamefont {C.}~\bibnamefont {Panda}},
  \bibinfo {author} {\bibfnamefont {G.}~\bibnamefont {Gabrielse}}, \bibinfo
  {author} {\bibfnamefont {E.}~\bibnamefont {Miloglyadov}}, \bibinfo {author}
  {\bibfnamefont {M.}~\bibnamefont {Quack}}, \bibinfo {author} {\bibfnamefont
  {G.}~\bibnamefont {Seyfang}}, \bibinfo {author} {\bibfnamefont
  {G.}~\bibnamefont {Wichmann}}, \bibinfo {author} {\bibfnamefont
  {S.}~\bibnamefont {Ospelkaus}}, \bibinfo {author} {\bibfnamefont
  {A.}~\bibnamefont {Kuhn}}, \bibinfo {author} {\bibfnamefont {S.}~\bibnamefont
  {Longhi}}, \bibinfo {author} {\bibfnamefont {A.}~\bibnamefont {Szameit}},
  \bibinfo {author} {\bibfnamefont {P.}~\bibnamefont {Pirro}}, \bibinfo
  {author} {\bibfnamefont {B.}~\bibnamefont {Hillebrands}}, \bibinfo {author}
  {\bibfnamefont {X.-F.}\ \bibnamefont {Zhu}}, \bibinfo {author} {\bibfnamefont
  {J.}~\bibnamefont {Zhu}}, \bibinfo {author} {\bibfnamefont {M.}~\bibnamefont
  {Drewsen}}, \bibinfo {author} {\bibfnamefont {W.~K.}\ \bibnamefont
  {Hensinger}}, \bibinfo {author} {\bibfnamefont {S.}~\bibnamefont {Weidt}},
  \bibinfo {author} {\bibfnamefont {T.}~\bibnamefont {Halfmann}}, \bibinfo
  {author} {\bibfnamefont {H.}~\bibnamefont {Wang}}, \bibinfo {author}
  {\bibfnamefont {G.~S.}\ \bibnamefont {Paraoanu}}, \bibinfo {author}
  {\bibfnamefont {N.~V.}\ \bibnamefont {Vitanov}}, \bibinfo {author}
  {\bibfnamefont {J.}~\bibnamefont {Mompart}}, \bibinfo {author} {\bibfnamefont
  {T.}~\bibnamefont {Busch}}, \bibinfo {author} {\bibfnamefont {T.~J.}\
  \bibnamefont {Barnum}}, \bibinfo {author} {\bibfnamefont {D.~D.}\
  \bibnamefont {Grimes}}, \bibinfo {author} {\bibfnamefont {R.~W.}\
  \bibnamefont {Field}}, \bibinfo {author} {\bibfnamefont {M.~G.}\ \bibnamefont
  {Raizen}}, \bibinfo {author} {\bibfnamefont {E.}~\bibnamefont {Narevicius}},
  \bibinfo {author} {\bibfnamefont {M.}~\bibnamefont {Auzinsh}}, \bibinfo
  {author} {\bibfnamefont {D.}~\bibnamefont {Budker}}, \bibinfo {author}
  {\bibfnamefont {A.}~\bibnamefont {P{\'a}lffy}}, \ and\ \bibinfo {author}
  {\bibfnamefont {C.~H.}\ \bibnamefont {Keitel}},\ }\href {\doibase
  10.1088/1361-6455/ab3995} {\bibfield  {journal} {\bibinfo  {journal} {J.
  Phys. B: At. Mol. Opt. Phys.}\ }\textbf {\bibinfo {volume} {52}},\ \bibinfo
  {pages} {202001} (\bibinfo {year} {2019})}\BibitemShut {NoStop}%
\bibitem [{\citenamefont {Bergmann}\ \emph {et~al.}(2015)\citenamefont
  {Bergmann}, \citenamefont {Vitanov},\ and\ \citenamefont
  {Shore}}]{10.1063/1.4916903}%
  \BibitemOpen
  \bibfield  {author} {\bibinfo {author} {\bibfnamefont {K.}~\bibnamefont
  {Bergmann}}, \bibinfo {author} {\bibfnamefont {N.~V.}\ \bibnamefont
  {Vitanov}}, \ and\ \bibinfo {author} {\bibfnamefont {B.~W.}\ \bibnamefont
  {Shore}},\ }\href {\doibase 10.1063/1.4916903} {\bibfield  {journal}
  {\bibinfo  {journal} {J. Chem. Phys.}\ }\textbf {\bibinfo {volume} {142}},\
  \bibinfo {pages} {170901} (\bibinfo {year} {2015})}\BibitemShut {NoStop}%
\bibitem [{\citenamefont {Chen}\ \emph {et~al.}(2011)\citenamefont {Chen},
  \citenamefont {Torrontegui},\ and\ \citenamefont
  {Muga}}]{PhysRevA.83.062116}%
  \BibitemOpen
  \bibfield  {author} {\bibinfo {author} {\bibfnamefont {X.}~\bibnamefont
  {Chen}}, \bibinfo {author} {\bibfnamefont {E.}~\bibnamefont {Torrontegui}}, \
  and\ \bibinfo {author} {\bibfnamefont {J.~G.}\ \bibnamefont {Muga}},\ }\href
  {\doibase 10.1103/PhysRevA.83.062116} {\bibfield  {journal} {\bibinfo
  {journal} {Phys. Rev. A}\ }\textbf {\bibinfo {volume} {83}},\ \bibinfo
  {pages} {062116} (\bibinfo {year} {2011})}\BibitemShut {NoStop}%
\bibitem [{\citenamefont {Baksic}\ \emph {et~al.}(2016)\citenamefont {Baksic},
  \citenamefont {Ribeiro},\ and\ \citenamefont
  {Clerk}}]{PhysRevLett.116.230503}%
  \BibitemOpen
  \bibfield  {author} {\bibinfo {author} {\bibfnamefont {A.}~\bibnamefont
  {Baksic}}, \bibinfo {author} {\bibfnamefont {H.}~\bibnamefont {Ribeiro}}, \
  and\ \bibinfo {author} {\bibfnamefont {A.~A.}\ \bibnamefont {Clerk}},\ }\href
  {\doibase 10.1103/PhysRevLett.116.230503} {\bibfield  {journal} {\bibinfo
  {journal} {Phys. Rev. Lett.}\ }\textbf {\bibinfo {volume} {116}},\ \bibinfo
  {pages} {230503} (\bibinfo {year} {2016})}\BibitemShut {NoStop}%
\bibitem [{\citenamefont {Fedoseev}\ \emph {et~al.}(2021)\citenamefont
  {Fedoseev}, \citenamefont {Luna}, \citenamefont {Hedgepeth}, \citenamefont
  {L\"offler},\ and\ \citenamefont {Bouwmeester}}]{PhysRevLett.126.113601}%
  \BibitemOpen
  \bibfield  {author} {\bibinfo {author} {\bibfnamefont {V.}~\bibnamefont
  {Fedoseev}}, \bibinfo {author} {\bibfnamefont {F.}~\bibnamefont {Luna}},
  \bibinfo {author} {\bibfnamefont {I.}~\bibnamefont {Hedgepeth}}, \bibinfo
  {author} {\bibfnamefont {W.}~\bibnamefont {L\"offler}}, \ and\ \bibinfo
  {author} {\bibfnamefont {D.}~\bibnamefont {Bouwmeester}},\ }\href {\doibase
  10.1103/PhysRevLett.126.113601} {\bibfield  {journal} {\bibinfo  {journal}
  {Phys. Rev. Lett.}\ }\textbf {\bibinfo {volume} {126}},\ \bibinfo {pages}
  {113601} (\bibinfo {year} {2021})}\BibitemShut {NoStop}%
\bibitem [{\citenamefont {Soh}\ \emph {et~al.}(2021)\citenamefont {Soh},
  \citenamefont {Chatterjee},\ and\ \citenamefont
  {Eichenfield}}]{PhysRevResearch.3.033027}%
  \BibitemOpen
  \bibfield  {author} {\bibinfo {author} {\bibfnamefont {D.}~\bibnamefont
  {Soh}}, \bibinfo {author} {\bibfnamefont {E.}~\bibnamefont {Chatterjee}}, \
  and\ \bibinfo {author} {\bibfnamefont {M.}~\bibnamefont {Eichenfield}},\
  }\href {\doibase 10.1103/PhysRevResearch.3.033027} {\bibfield  {journal}
  {\bibinfo  {journal} {Phys. Rev. Res.}\ }\textbf {\bibinfo {volume} {3}},\
  \bibinfo {pages} {033027} (\bibinfo {year} {2021})}\BibitemShut {NoStop}%
\bibitem [{\citenamefont {Vaecairn}\ \emph {et~al.}(2025)\citenamefont
  {Vaecairn}, \citenamefont {Reilly}, \citenamefont {Wilson}, \citenamefont
  {J{\"a}ger},\ and\ \citenamefont {Holland}}]{PhysRevA.111.033718}%
  \BibitemOpen
  \bibfield  {author} {\bibinfo {author} {\bibfnamefont {L.~H.~C.}\
  \bibnamefont {Vaecairn}}, \bibinfo {author} {\bibfnamefont {J.~T.}\
  \bibnamefont {Reilly}}, \bibinfo {author} {\bibfnamefont {J.~D.}\
  \bibnamefont {Wilson}}, \bibinfo {author} {\bibfnamefont {S.~B.}\
  \bibnamefont {J{\"a}ger}}, \ and\ \bibinfo {author} {\bibfnamefont
  {M.}~\bibnamefont {Holland}},\ }\href {\doibase 10.1103/PhysRevA.111.033718}
  {\bibfield  {journal} {\bibinfo  {journal} {Phys. Rev. A}\ }\textbf {\bibinfo
  {volume} {111}},\ \bibinfo {pages} {033718} (\bibinfo {year}
  {2025})}\BibitemShut {NoStop}%
\bibitem [{\citenamefont {Karasik}\ \emph {et~al.}(2008)\citenamefont
  {Karasik}, \citenamefont {Marzlin}, \citenamefont {Sanders},\ and\
  \citenamefont {Whaley}}]{PhysRevA.77.052301}%
  \BibitemOpen
  \bibfield  {author} {\bibinfo {author} {\bibfnamefont {R.~I.}\ \bibnamefont
  {Karasik}}, \bibinfo {author} {\bibfnamefont {K.-P.}\ \bibnamefont
  {Marzlin}}, \bibinfo {author} {\bibfnamefont {B.~C.}\ \bibnamefont
  {Sanders}}, \ and\ \bibinfo {author} {\bibfnamefont {K.~B.}\ \bibnamefont
  {Whaley}},\ }\href {\doibase 10.1103/PhysRevA.77.052301} {\bibfield
  {journal} {\bibinfo  {journal} {Phys. Rev. A}\ }\textbf {\bibinfo {volume}
  {77}},\ \bibinfo {pages} {052301} (\bibinfo {year} {2008})}\BibitemShut
  {NoStop}%
\bibitem [{\citenamefont {Wu}\ \emph {et~al.}(2012)\citenamefont {Wu},
  \citenamefont {Wang},\ and\ \citenamefont {Yi}}]{Wu_2012}%
  \BibitemOpen
  \bibfield  {author} {\bibinfo {author} {\bibfnamefont {S.~L.}\ \bibnamefont
  {Wu}}, \bibinfo {author} {\bibfnamefont {L.~C.}\ \bibnamefont {Wang}}, \ and\
  \bibinfo {author} {\bibfnamefont {X.~X.}\ \bibnamefont {Yi}},\ }\href
  {\doibase 10.1088/1751-8113/45/40/405305} {\bibfield  {journal} {\bibinfo
  {journal} {J. Phys. A: Math. Theor.}\ }\textbf {\bibinfo {volume} {45}},\
  \bibinfo {pages} {405305} (\bibinfo {year} {2012})}\BibitemShut {NoStop}%
\bibitem [{\citenamefont {Wu}\ \emph {et~al.}(2017)\citenamefont {Wu},
  \citenamefont {Huang}, \citenamefont {Li},\ and\ \citenamefont
  {Yi}}]{PhysRevA.96.042104}%
  \BibitemOpen
  \bibfield  {author} {\bibinfo {author} {\bibfnamefont {S.~L.}\ \bibnamefont
  {Wu}}, \bibinfo {author} {\bibfnamefont {X.~L.}\ \bibnamefont {Huang}},
  \bibinfo {author} {\bibfnamefont {H.}~\bibnamefont {Li}}, \ and\ \bibinfo
  {author} {\bibfnamefont {X.~X.}\ \bibnamefont {Yi}},\ }\href {\doibase
  10.1103/PhysRevA.96.042104} {\bibfield  {journal} {\bibinfo  {journal} {Phys.
  Rev. A}\ }\textbf {\bibinfo {volume} {96}},\ \bibinfo {pages} {042104}
  (\bibinfo {year} {2017})}\BibitemShut {NoStop}%
\bibitem [{\citenamefont {Paulisch}\ \emph {et~al.}(2016)\citenamefont
  {Paulisch}, \citenamefont {Kimble},\ and\ \citenamefont
  {Gonz{\'a}lez-Tudela}}]{Paulisch2016}%
  \BibitemOpen
  \bibfield  {author} {\bibinfo {author} {\bibfnamefont {V.}~\bibnamefont
  {Paulisch}}, \bibinfo {author} {\bibfnamefont {H.~J.}\ \bibnamefont
  {Kimble}}, \ and\ \bibinfo {author} {\bibfnamefont {A.}~\bibnamefont
  {Gonz{\'a}lez-Tudela}},\ }\href {\doibase 10.1088/1367-2630/18/4/043041}
  {\bibfield  {journal} {\bibinfo  {journal} {New J. Phys.}\ }\textbf {\bibinfo
  {volume} {18}},\ \bibinfo {pages} {043041} (\bibinfo {year}
  {2016})}\BibitemShut {NoStop}%
\bibitem [{\citenamefont {Zanner}\ \emph {et~al.}(2022)\citenamefont {Zanner},
  \citenamefont {Orell}, \citenamefont {Schneider}, \citenamefont {Albert},
  \citenamefont {Oleschko}, \citenamefont {Juan}, \citenamefont {Silveri},\
  and\ \citenamefont {Kirchmair}}]{Zanner2022}%
  \BibitemOpen
  \bibfield  {author} {\bibinfo {author} {\bibfnamefont {M.}~\bibnamefont
  {Zanner}}, \bibinfo {author} {\bibfnamefont {T.}~\bibnamefont {Orell}},
  \bibinfo {author} {\bibfnamefont {C.~M.~F.}\ \bibnamefont {Schneider}},
  \bibinfo {author} {\bibfnamefont {R.}~\bibnamefont {Albert}}, \bibinfo
  {author} {\bibfnamefont {S.}~\bibnamefont {Oleschko}}, \bibinfo {author}
  {\bibfnamefont {M.~L.}\ \bibnamefont {Juan}}, \bibinfo {author}
  {\bibfnamefont {M.}~\bibnamefont {Silveri}}, \ and\ \bibinfo {author}
  {\bibfnamefont {G.}~\bibnamefont {Kirchmair}},\ }\href {\doibase
  10.1038/s41567-022-01527-w} {\bibfield  {journal} {\bibinfo  {journal} {Nat.
  Phys.}\ }\textbf {\bibinfo {volume} {18}},\ \bibinfo {pages} {538} (\bibinfo
  {year} {2022})}\BibitemShut {NoStop}%
\bibitem [{SM()}]{SM}%
  \BibitemOpen
  \href@noop {} {}\bibinfo {note} {See Supplemental Material for detailed
  theoretical derivations, quantum-state routing, encoded-state transfer, and
  robustness analysis.}\BibitemShut {Stop}%
\bibitem [{\citenamefont {Pedersen}\ \emph {et~al.}(2007)\citenamefont
  {Pedersen}, \citenamefont {M{\o}ller},\ and\ \citenamefont
  {M{\o}lmer}}]{Pedersen2007}%
  \BibitemOpen
  \bibfield  {author} {\bibinfo {author} {\bibfnamefont {L.~H.}\ \bibnamefont
  {Pedersen}}, \bibinfo {author} {\bibfnamefont {N.~M.}\ \bibnamefont
  {M{\o}ller}}, \ and\ \bibinfo {author} {\bibfnamefont {K.}~\bibnamefont
  {M{\o}lmer}},\ }\href {\doibase 10.1016/j.physleta.2007.02.069} {\bibfield
  {journal} {\bibinfo  {journal} {Phys. Lett. A}\ }\textbf {\bibinfo {volume}
  {367}},\ \bibinfo {pages} {47} (\bibinfo {year} {2007})}\BibitemShut
  {NoStop}%
\bibitem [{\citenamefont {Lewis}\ and\ \citenamefont
  {Riesenfeld.}(1969)}]{Lewis}%
  \BibitemOpen
  \bibfield  {author} {\bibinfo {author} {\bibfnamefont {H.~R.}\ \bibnamefont
  {Lewis}}\ and\ \bibinfo {author} {\bibfnamefont {W.~B.}\ \bibnamefont
  {Riesenfeld.}},\ }\href {\doibase 10.1063/1.1664991} {\bibfield  {journal}
  {\bibinfo  {journal} {J. Math. Phys.}\ }\textbf {\bibinfo {volume} {10}},\
  \bibinfo {pages} {1458} (\bibinfo {year} {1969})}\BibitemShut {NoStop}%
\end{thebibliography}%
\clearpage
\onecolumngrid

\setcounter{section}{0}
\renewcommand{\thesection}{S\arabic{section}}

\setcounter{subsection}{0}
\renewcommand{\thesubsection}{\thesection.\arabic{subsection}}

\setcounter{figure}{0}
\renewcommand{\thefigure}{S\arabic{figure}}

\setcounter{equation}{0}
\renewcommand{\theequation}{S\arabic{equation}}

\renewcommand{\theHsection}{S\arabic{section}}
\renewcommand{\theHsubsection}{S\arabic{section}.\arabic{subsection}}
\renewcommand{\theHfigure}{S\arabic{figure}}
\renewcommand{\theHequation}{S\arabic{equation}}

\vspace{5em}
\begin{center}
    \textbf{\large Supplementary Materials: Invariant-Characterized Dissipation-Immune Dynamics and Quantum Encoding in Cascaded Quantum Systems}
\end{center}
\vspace{0.5em}

\sitableofcontents
\newpage

\sisection{Cascaded Master Equation and Propagation Phases}
\label{app:cascaded_master_equation}

We consider \(N\) bosonic nodes located at positions \(x_1<x_2<\cdots<x_N\) along a unidirectional waveguide. Propagation from node \(k\) to a downstream node \(j>k\) introduces a phase \(e^{ik_0(x_j-x_k)}\) and a delay \(\tau_{jk}=(x_j-x_k)/v_g\), where \(k_0\) and \(v_g\) are the waveguide wavenumber and group velocity, respectively. We assume that the propagation delays are negligible compared with the characteristic timescales of the node dynamics and the variation of their couplings. In this Markovian regime, the propagation phases are retained while the delayed interactions are treated as instantaneous.

Taking \(x_N\) as the phase reference, we write the node--waveguide coupling amplitudes as \(\gamma_j^{(x)}(t)=e^{ik_0(x_j-x_N)}\gamma_j(t)\), where \(\gamma_j(t)\) are generally complex controllable couplings. With the local coupling operators \(\mathcal L_j^{(x)}=[\gamma_j^{(x)}]^*c_j^{(x)}\), the cascaded master equation reads
\begin{equation}
\dot{\rho}
=-i[H_{\mathrm{loc}}+H_{\mathrm{cas}}^{(x)},\rho]
+\mathcal{D}\left[\sum_j L_j^{(x)}\right]\rho.
\label{eq:cascaded_me_phase}
\end{equation}
where \(H_{\rm loc}\) is the local node Hamiltonian, \(H_{\rm cas}^{(x)}=\sum_{j>k}\gamma_j^{(x)}[\gamma_k^{(x)}]^*c_j^{(x)\dagger}c_k^{(x)}/(2i) +\mathrm{H.c.}\), and  \(\mathcal D[L]\rho=L\rho L^\dagger-\{L^\dagger L,\rho\}/2\).
  The coefficients contain the relative propagation phases through \(\gamma_j^{(x)}[\gamma_k^{(x)}]^*=\gamma_j\gamma_k^*e^{ik_0(x_j-x_k)}\).
These fixed phases can be absorbed by the time-independent local transformation $c_j^{(x)}=e^{-ik_0(x_j-x_N)}c_j$.~\cite{PhysRevLett.78.3221,PhysRevLett.70.2269}. The collective jump operator then becomes \(\mathcal L=\sum_j\gamma_j^*c_j\), and the cascaded Hamiltonian takes the form \(H_{\rm cas}=\bm c^\dagger K\bm c\), with \(\bm c=(c_1,\ldots,c_N)^T\) and
\begin{equation}
K_{jj}=0,\qquad
K_{jk}=
\frac{\operatorname{sgn}(j-k)}{2i}
\gamma_j\gamma_k^*,
\quad j\neq k.
\label{eq:app_cascaded_matrix}
\end{equation}
In the interaction picture with respect to the local Hamiltonian, the master equation becomes
\begin{equation}
\dot\rho
=
-i[H_{\rm cas},\rho]
+\mathcal D[\mathcal L]\rho,
\label{eq:app_cascaded_final}
\end{equation}
which is the form used in the main text. Thus, fixed propagation phases can be absorbed into local node operators without requiring the node separations to be small compared with the wavelength. The spatial ordering remains encoded in \(\operatorname{sgn}(j-k)\), which determines the direction of the cascaded interactions. This description requires negligible propagation delays and does not eliminate additional time-dependent phases in the node--waveguide couplings. When propagation delays become relevant, the instantaneous cascaded master equation is no longer sufficient.

\sisection{Complete Protection Condition and Dynamical Invariants}
\label{app:probability_flow_derivation}

As established in the main text, dynamical protection of the whole dark space requires $P_D(K\bm b-i\dot{\bm b})=0$, implying
\begin{equation}
K\bm b-i\dot{\bm b}=\lambda\bm b.
\label{eq:app_parallel_condition}
\end{equation}
Since $K$ is Hermitian and $\bm b^\dagger\bm b=1$, we have $\lambda=\bm b^\dagger K\bm b-i\bm b^\dagger\dot{\bm b}\in\mathbb R$. To determine the corresponding constraints on the coupling amplitudes, we write \(\gamma_j(t)=\sqrt{\Gamma(t)p_j(t)}e^{i\phi_j(t)}\), where \(p_j=|\gamma_j|^2/\Gamma\) is the normalized coupling strength, with \(\sum_jp_j=1\). The components of the normalized bright vector are \(b_j=\sqrt{p_j}e^{i\phi_j}\). Using \(K_{jk}=\operatorname{sgn}(j-k)\gamma_j\gamma_k^*/(2i)\) for \(j\neq k\), we obtain \([K\bm b]_j=-\Gamma b_jQ_j[\bm p]/(2i)\), where \(Q_j[\bm p]=\sum_{k>j}p_k-\sum_{k<j}p_k\) describes the directional imbalance of normalized coupling strengths. Substituting this result and \(\dot b_j/b_j=\dot p_j/(2p_j)+i\dot\phi_j\) into Eq.~\eqref{eq:app_parallel_condition}, we find \(\dot\phi_j+i(\Gamma Q_j[\bm p]-\dot p_j/p_j)/2=\lambda\). Since \(\lambda\) is real, separating the real and imaginary parts yields
\begin{subequations}
\label{eq:app_complex_matching_components}
\begin{align}
\dot p_j
&=
\Gamma p_j Q_j[\bm p],
\qquad
\dot\phi_j
=
\lambda(t),
\qquad j=1,\ldots,N.
\end{align}
\end{subequations}

Equation~\eqref{eq:app_complex_matching_components} determines the evolution of the normalized coupling strengths, ensuring that the interaction-induced mixing is cancelled by the  contribution from the moving basis. Meanwhile, it requires all relative coupling phases to remain constant, \(d(\phi_i-\phi_j)/dt=0\). The remaining common phase is a gauge degree of freedom. Defining \(\Phi(t)=\int_0^t\lambda(t')\,dt'\), the transformation \(\bm b\to e^{-i\Phi}\bm b\) sets \(\lambda=0\) without changing the bright or dark projectors. The constant relative phases can also be absorbed into time-independent redefinitions of the local node operators. Therefore, on intervals where all $p_j>0$, every solution satisfying the complete protection condition admits a positive-real representative.

To solve Eq.~\eqref{eq:app_complex_matching_components}, we introduce the cumulative normalized coupling strengths \(F_m(t)=\sum_{j=1}^{m}p_j(t)\), with \(m=1,\ldots,N-1\). Differentiating \(F_m\) and substituting the probability-flow equations, we obtain
\begin{equation}
\begin{aligned}
\dot F_m
=\Gamma\sum_{j=1}^{m}p_jQ_j[\bm p]
=\Gamma\left[
\sum_{1\leq j<k\leq m}p_jp_k
-\sum_{1\leq k<j\leq m}p_jp_k
+\sum_{j\leq m<k}p_jp_k
\right].
\end{aligned}
\end{equation}
The first two sums describe contributions between nodes within the subset \(\{1,\ldots,m\}\). They cancel exactly because each pair appears with opposite signs. The remaining terms involve pairs of nodes on opposite sides of the partition \(\{1,\ldots,m\}\,|\,\{m+1,\ldots,N\}\). Consequently,
\begin{equation}
\begin{aligned}
\dot F_m
&=\Gamma\sum_{j=1}^{m}\sum_{k=m+1}^{N}p_jp_k=\Gamma
\left(\sum_{j=1}^{m}p_j\right)
\left(\sum_{k=m+1}^{N}p_k\right)=\Gamma F_m(1-F_m).
\end{aligned}
\label{eq:app_cumulative_logistic}
\end{equation}
Here, we have used the normalization condition \(\sum_jp_j=1\). This result shows that the evolution of each \(F_m\) depends only on the total normalized coupling strengths on the two sides of the partition, regardless of their distribution among individual nodes. Therefore, the original coupled equations for the normalized coupling strengths reduce to \(N-1\) decoupled logistic equations for the cumulative quantities \(F_m\).

Introducing the integrated coupling strength $\tau(t)=\int_0^t\Gamma(t')\,dt'$ and the logit transformation $\operatorname{logit}x=\ln[x/(1-x)]$, we obtain
\begin{equation}
\operatorname{logit}F_m(t)
=
\tau(t)+\kappa_m,
\qquad
\kappa_m=\operatorname{logit}F_m(0).
\label{eq:app_logit_solution}
\end{equation}
Equivalently, the cumulative quantities are given by \( F_m(t) = \left[ 1+ \frac{1-F_m(0)}{F_m(0)} e^{-\tau(t)} \right]^{-1} \).
Equation~\eqref{eq:app_logit_solution} shows that all $N-1$ cumulative logits undergo the same translation $\tau(t)$, so their adjacent differences remain constant:
\begin{equation}
\Delta_m
=
\operatorname{logit}F_m(t)
-
\operatorname{logit}F_{m+1}(t)
=
\kappa_m-\kappa_{m+1},
\qquad
m=1,\ldots,N-2.
\label{eq:app_logit_offset_invariants}
\end{equation}
We identify these $N-2$ conserved quantities $\Delta_m$ as dynamical invariants. Their physical significance can be understood from the degrees of freedom of the node--waveguide couplings. The $N$ coupling amplitudes consist of an overall coupling rate $\Gamma(t)$ and $N-1$ independent normalized coupling strengths $p_j(t)$, which determine the instantaneous dark space. The $N-2$ independent invariants constrain these normalized coupling strengths to a one-dimensional trajectory. Once the initial coupling ratios are fixed, the only remaining time-dependent control is $\Gamma(t)$, which determines the evolution speed along this trajectory. Thus, although the dark space has dimension $N-1$, its evolution under the complete protection condition is governed by a single control function, rather than allowing independent control of all dark vectors.

These invariants also allow us to reconstruct the general node--waveguide coupling waveforms satisfying the complete protection condition. Taking $\kappa_1$ as the reference, we have $\kappa_m=\kappa_1-\sum_{\ell=1}^{m-1}\Delta_\ell$, yielding
\begin{equation}
F_m(t)
=
\sigma\left[`
\tau(t)+\kappa_1
-\sum_{\ell=1}^{m-1}\Delta_\ell
\right],
\qquad
m=1,\ldots,N-1,
\label{eq:app_cumulative_reconstruction}
\end{equation}
where $\sigma(x)=(1+e^{-x})^{-1}$. Using $p_j=F_j-F_{j-1}$, we obtain the general solution for the complex node--waveguide couplings,
\begin{equation}
\gamma_j(t)
=
e^{i[\phi_j^{(0)}+\Phi(t)]}
\sqrt{
\Gamma(t)
\left[
F_j(t)-F_{j-1}(t)
\right]
},
\label{eq:app_exact_matched_waveforms}
\end{equation}
where the relative phases $\phi_i^{(0)}-\phi_j^{(0)}$ remain constant and $\Phi(t)$ is a common gauge phase. These expressions provide the general node--waveguide coupling waveforms satisfying the complete protection condition.

\sisection{Invariant-Based Quantum-State Routing}
\label{app:invariant_routing}
\label{app:three_node_realizations}

\sisubsection{Three-Node Dynamics and Protection}
\label{app:three_node_angular_reduction}

We first verify the dynamical protection of the dark states constructed for three-node quantum state routing in the main text and establish the relationship between the angular parameters and the dynamical invariant. In the single-excitation subspace, the bright state and the two orthonormal dark states are
\begin{align}
|B\rangle&=\sin\theta\,|1\rangle_1+\cos\theta(\cos\eta\,|1\rangle_2+\sin\eta\,|1\rangle_3),
\label{eq:three_node_common_bright}\\
|D_1\rangle&=\cos\theta\,|1\rangle_1-\sin\theta(\cos\eta\,|1\rangle_2+\sin\eta\,|1\rangle_3),\\
|D_2\rangle&=-\sin\eta\,|1\rangle_2+\cos\eta\,|1\rangle_3.
\label{eq:three_node_common_dark_frame}
\end{align}
Let $\bm b$, $\bm d_1$, and $\bm d_2$ denote  the corresponding bright and dark parameter vectors  and define $\mathcal E=(\bm b,\bm d_1,\bm d_2)$. In the moving frame, $h_{\rm eff}=\mathcal E^\dagger K\mathcal E-i\mathcal E^\dagger\dot{\mathcal E}$. The dark--bright matrix elements are
\begin{equation}
\begin{aligned}
(h_{\rm eff})_{D_1B}&=i\left(\frac{\Gamma}{4}\sin2\theta-\dot\theta\right),\quad
(h_{\rm eff})_{D_2B}=-i\cos\theta\left(\frac{\Gamma}{4}\cos^2\theta\sin2\eta+\dot\eta\right).
\end{aligned}
\end{equation}
Introducing $\mathcal X=\Gamma\sin2\theta/4-\dot\theta$ and $\mathcal Y=\Gamma\cos^2\theta\sin2\eta/4+\dot\eta$, the full matrix becomes
\begin{equation}
h_{\rm eff}=\begin{pmatrix}
0&-i\mathcal X&i\cos\theta\,\mathcal Y\\
i\mathcal X&0&-i\sin\theta\,\mathcal Y\\
-i\cos\theta\,\mathcal Y&i\sin\theta\,\mathcal Y&0
\end{pmatrix}.
\label{eq:app_three_node_heff}
\end{equation}
The complete protection condition is equivalent to $\mathcal X=\mathcal Y=0$, giving
\begin{equation}
\dot\theta
=
\Gamma\sin2\theta/4,
\qquad
\dot\eta
=
-\Gamma\cos^2\theta\sin2\eta/4.
\label{eq:app_three_node_matching_angles}
\end{equation}
These conditions also remove the coupling between the two dark states, so $h_{\rm eff}=0$ in this moving frame. In particular, the expansion coefficients of a protected state in the basis $(|D_1\rangle,|D_2\rangle)$ remain constant.

For comparison with the general solution, the corresponding normalized coupling strength equations are
\begin{equation}
\dot p_1=\Gamma p_1(p_2+p_3),\qquad \dot p_2=\Gamma p_2(p_3-p_1),\qquad \dot p_3=-\Gamma p_3(p_1+p_2).
\label{eq:app_three_probability_flow}
\end{equation}
Substitution of the angular parametrization into these equations reproduces Eq.~\eqref{eq:app_three_node_matching_angles}. In terms of the reduced time $\tau(t)=\int_0^t\Gamma(t')\,dt'$, the angular equations can also be written as
\begin{equation}
\theta'
=
\sin2\theta/4,
\qquad
\eta'
=
-\cos^2\theta\sin2\eta/4.
\label{eq:app_three_node_reduced_flow}
\end{equation}
Their analytical solution is
\begin{equation}
\tan\theta(\tau)=\tan\theta(0)e^{\tau/2},\qquad \sin\theta(\tau)\tan\eta(\tau)=C,
\label{eq:app_three_node_complete_solution}
\end{equation}
where $C$ is constant. In particular, $C^2=\sin^2\theta\tan^2\eta=p_1p_3/p_2$. For $N=3$, the invariant in Eq.~\eqref{eq:invariants} becomes
\begin{equation}
\Delta_1=\ln\frac{p_1p_3}{(p_1+p_2)(p_2+p_3)}
=\ln\frac{p_1p_3}{p_2+p_1p_3}
=\ln\frac{C^2}{1+C^2}.
\label{eq:app_three_node_C_Delta_relation}
\end{equation}
Thus, $C$ is an alternative representation of the same dynamical invariant $\Delta_1$, rather than an additional independent conserved quantity. The invariant determines the geometric shape of the protected trajectory in the $(\theta,\eta)$ plane through Eq.~\eqref{eq:app_three_node_complete_solution}. In the following, we establish how the desired routing outcome determines this invariant.

\sisubsection{Inverse Design of One-to-Many Routing}
\label{app:four_node_logit_routing}

We now use the invariants to design routing from an input node to prescribed downstream populations. We first derive the exact finite-time relation between the invariant and the routing outcome for three nodes. The protected dark state $|D_1\rangle$ has the instantaneous populations
\begin{equation}
\mathcal P_1=1-p_1,\qquad
\mathcal P_2=\frac{p_1p_2}{1-p_1},\qquad
\mathcal P_3=\frac{p_1p_3}{1-p_1}.
\label{eq:app_three_node_state_populations}
\end{equation}
Using $C^2=p_1p_3/p_2$ and $p_2+p_3=1-p_1$, these populations become
\begin{equation}
\mathcal P_2=\frac{p_1^2}{p_1+C^2},\qquad
\mathcal P_3=\frac{p_1C^2}{p_1+C^2},\qquad
\frac{\mathcal P_3}{\mathcal P_2}=\frac{C^2}{p_1}.
\label{eq:app_three_node_finite_branching}
\end{equation}
The last equality is exact at any time along the protected trajectory. When $p_1(\tau_f)\to1$, it reduces to the limiting branching probabilities
\begin{equation}
\mathcal P_2(\tau_f)\to\frac{1}{1+C^2}=1-e^{\Delta_1},\qquad
\mathcal P_3(\tau_f)\to\frac{C^2}{1+C^2}=e^{\Delta_1}.
\label{eq:app_three_node_branching}
\end{equation}
Consequently, a desired downstream population ratio determines the invariant required for inverse design. For a finite-time endpoint $p_1(\tau_f)=1-\epsilon_f$, the exact design conditions are
\begin{equation}
\begin{aligned}
C^2&=(1-\epsilon_f)\frac{\mathcal P_3(\tau_f)}{\mathcal P_2(\tau_f)},\quad
\Delta_1=\ln\frac{(1-\epsilon_f)\mathcal P_3(\tau_f)}{\mathcal P_2(\tau_f)+(1-\epsilon_f)\mathcal P_3(\tau_f)}.
\end{aligned}
\label{eq:app_three_node_finite_inverse}
\end{equation}
Here $\mathcal P_2(\tau_f)+\mathcal P_3(\tau_f)=1-\epsilon_f$ for exact initialization in $|D_1(0)\rangle$. The ideal-endpoint relation $\Delta_1\simeq\ln\mathcal P_3(\tau_f)$ is recovered when $\epsilon_f\ll1$.
\begin{figure}[t]
\centering
\includegraphics[width=0.9\linewidth]{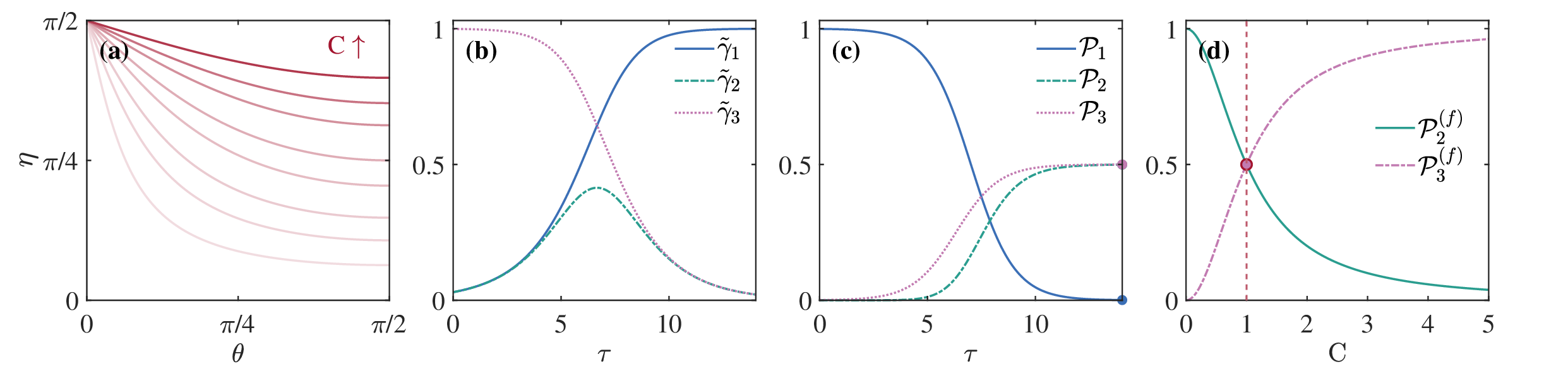}
\caption{Inverse design and protected routing in a three-node network. (a) Protected trajectories in the $(\theta,\eta)$ plane for $C=0.2,0.35,0.5,0.75,1,1.5,2$, and $3$. (b) Normalized coupling amplitudes $\tilde\gamma_j=\gamma_j/\sqrt\Gamma$ for $C=1$. (c) Populations $\mathcal P_1,\mathcal P_2,\mathcal P_3$ of the protected dark state along the same trajectory. (d) Limiting downstream branching probabilities as functions of $C$. In panels (b) and (c), $\theta(0)=0.03$ and $\theta(\tau_f)=\pi/2-0.03$.}
\label{fig:S1_three_two}
\end{figure}

To initialize the excitation at the first node, i.e., $|D_1(0)\rangle\simeq|1\rangle_1$, we choose $\theta(0)\simeq0$, which fixes $p_1(0)=\epsilon_i\ll1$ but leaves $p_2(0)$ and $p_3(0)$ undetermined. Once the dynamical invariant is specified by the desired downstream splitting ratio, the remaining initial normalized coupling strengths follow uniquely:
\begin{equation}
p_2(0)=\frac{\epsilon_i(1-\epsilon_i)}{\epsilon_i+C^2},\qquad p_3(0)=\frac{C^2(1-\epsilon_i)}{\epsilon_i+C^2}.
\label{eq:app_three_node_inverse_initial}
\end{equation}
The general analytical solution in Eq.~\eqref{eq:normalized_coupling_trajectory} then fixes the protected trajectory. Equivalently, the angular solution gives the node--waveguide coupling amplitudes
\begin{equation}
\begin{aligned}
\gamma_1
=
\sqrt{\Gamma}\sin\theta,
\quad
\gamma_2=
\sqrt{\Gamma}\,
\frac{\cos\theta\sin\theta}
{\sqrt{\sin^2\theta+C^2}},
\quad
\gamma_3
=
\sqrt{\Gamma}\,
\frac{C\cos\theta}
{\sqrt{\sin^2\theta+C^2}}.
\end{aligned}
\label{eq:app_three_node_gamma_waveforms}
\end{equation}
With $p_1(\tau_f)=1-\epsilon_f$, the accumulated coupling strength required to reach the final point is $\tau_f=\ln[(1-\epsilon_f)(1-\epsilon_i)/(\epsilon_f\epsilon_i)]$. The remaining freedom in the protocol is the total coupling-rate envelope $\Gamma(t)$, which fixes the physical-time parametrization of the already determined trajectory.
Figure~\ref{fig:S1_three_two}(a) shows how different prescribed invariants generate different protected trajectories. Figures~\ref{fig:S1_three_two}(b) and \ref{fig:S1_three_two}(c) give the reconstructed coupling amplitudes and the resulting state populations for $C=1$, while Fig.~\ref{fig:S1_three_two}(d) shows the limiting output distributions. The finite-time corrections to the routing ratio are given by Eq.~\eqref{eq:app_three_node_finite_inverse}.

The same procedure extends to an arbitrary $N$-node cascaded network. For positive real coupling amplitudes, consider the normalized dark state
\begin{equation}
|\widetilde D_1\rangle=\sqrt{1-p_1}\,|1\rangle_1-\sqrt{p_1}\,|\chi_{\rm out}\rangle,
\label{eq:app_routing_dark_vector}
\end{equation}
where $|\chi_{\rm out}\rangle=\sum_{j=2}^N\sqrt{p_j/(1-p_1)}\,|1\rangle_j$. The corresponding dark parameter vector $\widetilde{\bm d}_1$ satisfies $K\widetilde{\bm d}_1-i\dot{\widetilde{\bm d}}_1=0$ when the complete protection condition holds. Hence, this dark state constitutes an exact protected channel, with downstream populations $\mathcal P_j(t)=p_1(t)p_j(t)/[1-p_1(t)]$ for $j\geq2$.

For a prescribed normalized downstream distribution $q_j>0$, with $\sum_{j=2}^Nq_j=1$, the desired routing task is
\begin{equation}
|1\rangle_1\longrightarrow-|\chi_{\rm tar}\rangle,\qquad
|\chi_{\rm tar}\rangle=\sum_{j=2}^N\sqrt{q_j}\,|1\rangle_j.
\label{eq:app_four_node_target_routing_state}
\end{equation}
At a finite terminal time $T$, choose $p_1(T)=1-\epsilon_f$ and $p_j(T)=\epsilon_fq_j$ for $j\geq2$, where $0<\epsilon_f\ll1$. Then $|\widetilde D_1(T)\rangle=\sqrt{\epsilon_f}|1\rangle_1-\sqrt{1-\epsilon_f}|\chi_{\rm tar}\rangle$, and the fidelity with the target downstream state is exactly $1-\epsilon_f$ for exact dark-state initialization. Thus, the desired final populations fix the terminal normalized coupling strengths and, through the invariants, the entire protected trajectory.

For explicit reconstruction, define $Q_m=\sum_{j=m+1}^Nq_j$ for $m=1,\ldots,N-1$, so that $Q_1=1$. The terminal cumulative strengths are $F_m(T)=1-\epsilon_fQ_m$. Substituting them into Eq.~\eqref{eq:invariants} gives the required invariant values
\begin{equation}
\Delta_m=\ln\frac{Q_{m+1}(1-\epsilon_fQ_m)}{Q_m(1-\epsilon_fQ_{m+1})},\qquad m=1,\ldots,N-2.
\label{eq:app_general_routing_invariants}
\end{equation}
To fix the initial point, choose $p_1(0)=\epsilon_i$ with $0<\epsilon_i\ll1$. Then $s(0)=\kappa_1=\operatorname{logit}\epsilon_i$, and Eq.~\eqref{eq:normalized_coupling_trajectory} gives all remaining $p_j(0)$ directly. The required accumulated coupling strength is
\begin{equation}
\tau_f=\ln\frac{(1-\epsilon_f)(1-\epsilon_i)}{\epsilon_f\epsilon_i}=\int_0^T\Gamma(t)\,dt.
\label{eq:app_four_node_required_action}
\end{equation}
The complete coupling profiles follow from $\gamma_j(t)=\sqrt{\Gamma(t)p_j(t)}$, where the $p_j(t)$ are given by Eq.~\eqref{eq:normalized_coupling_trajectory}. The inverse-design procedure is therefore
\begin{equation}
\{q_j\}_{j=2}^N\;\xrightarrow{\;\epsilon_f\;}\;\{\Delta_m\}_{m=1}^{N-2}
\;\xrightarrow{\;\epsilon_i\;}\;\{p_j(t)\}_{j=1}^{N}
\;\xrightarrow{\;\Gamma(t)\;}\;\{\gamma_j(t)\}_{j=1}^{N}.
\label{eq:app_routing_inverse_design}
\end{equation}

\begin{figure}[t]
\centering
\includegraphics[width=0.9\linewidth]{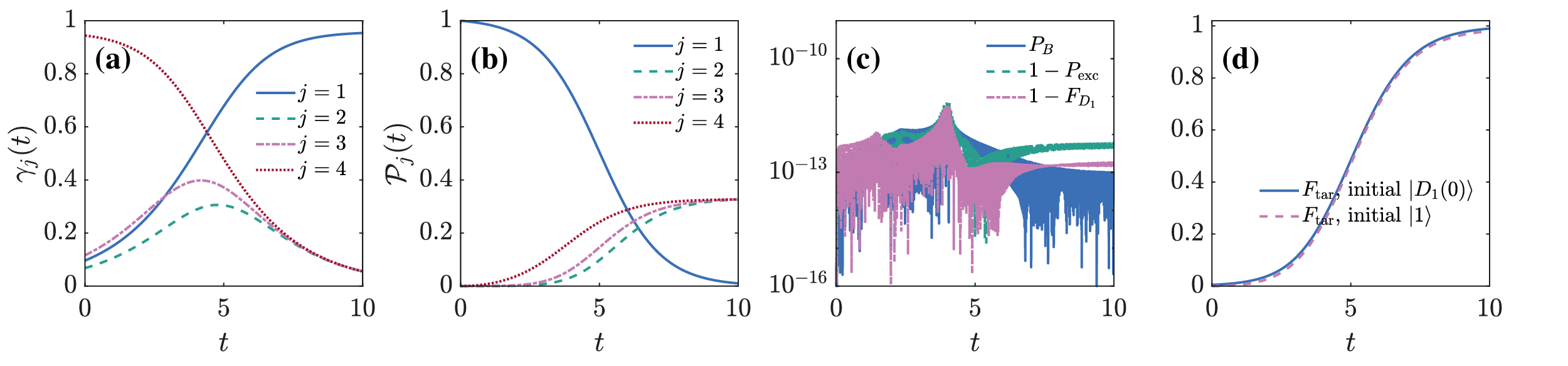}
\caption{Inverse design under the complete protection condition for equal one-to-three routing in a four-node network, with $\epsilon_i=\epsilon_f=10^{-2}$ and $\Gamma(t)=\Gamma_0$. (a) Normalized coupling amplitudes $\tilde\gamma_j=\gamma_j/\sqrt{\Gamma_0}$. (b) Node populations for initialization in $|1\rangle_1$. (c) Bright-state population, excitation loss, and routing-state error for exact dark-state initialization. (d) Target fidelities for exact dark-state and physical-node initializations.}
\label{fig:app_logit_four}
\end{figure}

As a four-node illustration, we prescribe equal one-to-three routing with $q_2=q_3=q_4=1/3$ and choose $\epsilon_i=\epsilon_f=10^{-2}$ and $\Gamma(t)=\Gamma_0$. The analytically reconstructed couplings are substituted into the original cascaded master equation to verify the routing dynamics.
Figure~\ref{fig:app_logit_four} shows the reconstructed coupling profiles and the corresponding routing dynamics. For exact dark-state initialization, the bright-state population, excitation loss, and routing-state error remain at the numerical floor. The final target fidelities approach $1-\epsilon_f$ and approximately $(1-\epsilon_i)(1-\epsilon_f)$ for exact dark-state and physical-node initializations, respectively. The results demonstrate that the desired downstream distribution can be achieved using the coupling profiles reconstructed from the dynamical invariants.

\sisection{Reduced Protection Condition}
\label{app:partial_matching}

In this section, we derive the conditions for dynamical closure of a selected subspace of the instantaneous dark parameter space and illustrate the resulting state-selective dynamics in a three-node network. We consider an \(r\)-dimensional parameter subspace \(\mathcal S_r(t)\subseteq\mathcal H_D^s(t)\), where \(1\leq r\leq N-1\). Let \(W=(\bm w_1,\ldots,\bm w_r)\) be an orthonormal frame of dark parameter vectors spanning \(\mathcal S_r\), with \(W^\dagger W=I_r\) and projector \(P_S=WW^\dagger\). Instantaneous darkness requires \(\bm b^\dagger W=0\), or equivalently \(P_DP_S=P_S\). However, the coherent interactions and the time dependence of the basis can induce coupling between the selected subspace and its orthogonal complement. Exact protection with rank \(r\) therefore requires
\begin{equation}
\bm b^\dagger W=0,
\qquad
(I_N-P_S)(KW-i\dot W)=0.
\label{eq:general_partial_matching_conditions}
\end{equation}
The second condition eliminates coupling to both the bright parameter space and the remaining dark parameter subspace, while allowing coherent evolution within the selected subspace.

Since \(KW-i\dot W\) lies within the range of \(W\), it can be written as \(KW-i\dot W=WA\), where \(A=W^\dagger KW-iW^\dagger\dot W\) is Hermitian. Eliminating this basis-dependent internal evolution gives the projector form
\begin{equation}
i\dot P_S=[K,P_S],
\qquad
P_DP_S=P_S.
\label{eq:general_partial_matching_projector}
\end{equation}
The first equation has the form of a Lewis--Riesenfeld dynamical-invariant condition~\cite{Lewis,PhysRevA.83.062116}, while the second ensures that the protected parameter subspace remains within the instantaneous dark parameter space.

The protection rank \(r=\operatorname{rank}P_S\) specifies the dimension of the protected parameter subspace. For \(r=N-1\), one has \(P_S=P_D\), and Eq.~\eqref{eq:general_partial_matching_projector} recovers the complete protection condition \(P_D(K\bm b-i\dot{\bm b})=0\). For \(r<N-1\), only a selected subspace of the dark parameter space is protected, while the remaining dark parameter vectors may couple to the bright parameter vector. Reducing the protection rank therefore relaxes the constraints on the coupling trajectories and provides additional freedom for protected quantum-state transport.

We illustrate the reduced protection condition in a three-node network, where the instantaneous single-excitation dark state space is two-dimensional. Using the bright--dark state basis introduced in Sec.~\ref{app:invariant_routing}, we parameterize the selected dark state and its orthogonal dark state as
\begin{equation}
|W\rangle
=
\cos\chi\,|D_1\rangle
+
\sin\chi\,|D_2\rangle,
\quad
|D_\perp\rangle
=
-\sin\chi\,|D_1\rangle
+
\cos\chi\,|D_2\rangle.
\label{eq:three_node_orthogonal_dark_state}
\end{equation}
Here, \(\chi(t)\) specifies the orientation of the protected dark state within the chosen instantaneous dark state basis. Rank-one protection requires the selected dark state to remain decoupled from both the bright state \(|B\rangle\) and the orthogonal dark state \(|D_\perp\rangle\), without imposing protection on the latter.

Let \(\bm w\) and \(\bm d_\perp\) denote the dark parameter vectors corresponding to \(|W\rangle\) and \(|D_\perp\rangle\), respectively. In the moving parameter basis \(\mathcal E_{\rm sel}=(\bm b,\bm w,\bm d_\perp)\), the effective dynamical matrix is
\begin{equation}
h_{\rm eff}^{(\rm sel)}
=
\begin{pmatrix}
0 & i\mathcal R_B & i\mathcal G\\
-i\mathcal R_B & 0 & i\mathcal R_D\\
-i\mathcal G & -i\mathcal R_D & 0
\end{pmatrix},
\label{eq:three_node_selected_heff}
\end{equation}
where \(\mathcal R_B=-\mathcal X\cos\chi+\cos\theta\,\mathcal Y\sin\chi\), \(\mathcal R_D=\dot\chi-\sin\theta\,\mathcal Y\), and \(\mathcal G=\mathcal X\sin\chi+\cos\theta\,\mathcal Y\cos\chi\). Here, \(\mathcal X=\Gamma\sin2\theta/4-\dot\theta\) and \(\mathcal Y=\Gamma\cos^2\theta\sin2\eta/4+\dot\eta\), as defined in the three-node complete protection analysis.

Rank-one protection requires \(\mathcal R_B=\mathcal R_D=0\), while \(\mathcal G\) remains unconstrained. These conditions give \(\mathcal Y=\dot\chi/\sin\theta\) and \(\mathcal X=\dot\chi\cot\theta\tan\chi\), away from coordinate singularities. The corresponding angular equations are
\begin{equation}
\begin{aligned}
\dot\theta
&=
\frac{\Gamma}{4}\sin2\theta
-\dot\chi\,\cot\theta\tan\chi,\quad
\dot\eta
=
-\frac{\Gamma}{4}\cos^2\theta\sin2\eta
+\frac{\dot\chi}{\sin\theta}.
\end{aligned}
\label{eq:three_node_selected_eta}
\end{equation}
Unlike complete protection, these equations allow the protected dark state to rotate within the instantaneous single-excitation dark state space relative to the basis \((|D_1\rangle,|D_2\rangle)\). In inverse design, an admissible trajectory \(\chi(t)\) can be prescribed, while the protection equations determine \(\theta(t)\) and \(\eta(t)\), and hence the physical node--waveguide couplings. The angle \(\chi\) parameterizes the protected dark state rather than an additional independently implemented interaction.

For \(\theta(0)\ll1\) and \(\chi(0)=0\), the selected dark state satisfies \(|W(0)\rangle\simeq|1\rangle_1\). In the transfer limit \(\theta(T)\to\pi/2\), it approaches
\begin{equation}
|W(T)\rangle
\longrightarrow
-\cos(\eta_T-\chi_T)|1\rangle_2
-\sin(\eta_T-\chi_T)|1\rangle_3.
\label{eq:three_node_selected_final_state}
\end{equation}
Defining the output angle \(\alpha_f=\eta_T-\chi_T\), the limiting branching probabilities are \(\mathcal P_2^{(f)}=\cos^2\alpha_f\) and \(\mathcal P_3^{(f)}=\sin^2\alpha_f\). Thus, the final distribution depends on the orientation of the selected dark state rather than on \(\eta_T\) alone.

To illustrate the state-selective dynamics, we use the reduced time \(\tau=\int_0^t\Gamma(t')\,dt'\) and choose \(\tau_f=12\), \(\theta(0)=0.05\), and \(\eta(0)=1.25\). We set the target output angle to \(\alpha_f=\pi/4\) and determine \(\chi_f\) from \(\eta(\tau_f)-\chi_f=\alpha_f\). We choose the smooth profile \(\chi(\tau)=\chi_f(10u^3-15u^4+6u^5)\), where \(u=\tau/\tau_f\), so that \(d\chi/d\tau\) vanishes at both endpoints. To quantify the selective protection, we propagate states initialized in \(|W(0)\rangle\) and \(|D_\perp(0)\rangle\) under the non-Hermitian effective dynamics. Their accumulated radiative losses are
\begin{equation}
\mathcal L_s(\tau)
=
1-\langle\psi_s(\tau)|\psi_s(\tau)\rangle
=
\int_0^\tau |c_B^{(s)}(\tau')|^2\,d\tau',
\qquad s=W,\perp,
\label{eq:three_node_rank_one_loss}
\end{equation}
where \(c_B^{(s)}(\tau)=\langle B(\tau)|\psi_s(\tau)\rangle\) is the instantaneous bright-state amplitude.

\begin{figure*}[t]
\centering
\includegraphics[width=\textwidth]{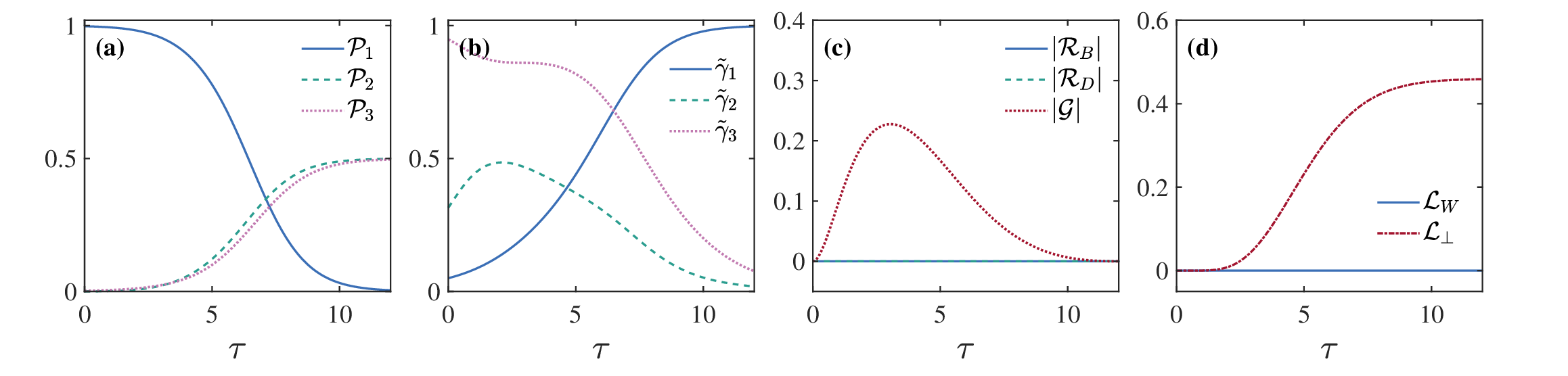}
\caption{
Rank-one state-selective protection in the three-node network.
(a) Node populations \(\mathcal P_1,\mathcal P_2,\mathcal P_3\) of the protected state.
(b) Normalized coupling amplitudes \(\tilde{\gamma}_j=\gamma_j/\sqrt{\Gamma}\).
(c) Protection residuals \(|\mathcal R_B|\) and \(|\mathcal R_D|\), together with the unconstrained coupling \(|\mathcal G|\).
(d) Accumulated radiative losses \(\mathcal L_W\) and \(\mathcal L_\perp\) of the states initialized in the protected and orthogonal dark states.
Parameters are \(\tau_f=12\), \(\theta(0)=0.05\), and \(\eta(0)=1.25\), with the target output angle \(\alpha_f=\pi/4\).
}
\label{fig:three_node_rank_one}
\end{figure*}

Figure~\ref{fig:three_node_rank_one}(a) shows the transfer of excitation from node \(1\) to nodes \(2\) and \(3\), with nearly equal final populations. The corresponding coupling amplitudes in Fig.~\ref{fig:three_node_rank_one}(b) are determined by the rank-one protection equations. Figure~\ref{fig:three_node_rank_one}(c) shows that \(|\mathcal R_B|\) and \(|\mathcal R_D|\) remain at numerical precision, while \(|\mathcal G|\) can remain finite. Consequently, the selected dark state remains protected even when the orthogonal dark state couples to the bright state. This distinction is confirmed by Fig.~\ref{fig:three_node_rank_one}(d), where \(\mathcal L_W\) remains negligible while \(\mathcal L_\perp\) becomes finite. These results demonstrate that rank-one protection enables protected state transport without requiring dynamical closure of the entire dark parameter space.

\sisection{Protected Quantum Encoding in a Four-Node Network}
\label{app:four_node_realizations}

We consider the four-node network and the bright--dark basis defined in the main text. Using the angular parameterization introduced in the main text, the complete protection condition gives
\begin{equation}
\begin{aligned}
\theta'&=\sin2\theta/4,\quad
\eta_{\rm u}'=-\sin^2\theta\sin2\eta_{\rm u}/4,\quad
\eta_{\rm d}'=-\cos^2\theta\sin2\eta_{\rm d}/4,
\end{aligned}
\label{eq:four_node_pair_matching_flow}
\end{equation}
where the prime denotes differentiation with respect to $\tau=\Gamma_0t$. These equations determine the protected trajectory of the three-dimensional dark parameter space. To examine how this trajectory constrains quantum information transfer between the upstream and downstream encoding spaces, we first establish the evolution of the bright and dark parameter vectors. Let $\bm d_\mu$ with $\mu={\rm u,m,d}$ denote the dark parameter vectors corresponding to the dark states $|D_\mu\rangle$ defined in the main text. Defining the dimensionless cascaded matrix $\mathcal K[\bm b]$ by $\mathcal K_{jk}=\operatorname{sgn}(j-k)b_jb_k^*/(2i)$ for $j\neq k$ and $\mathcal K_{jj}=0$, direct substitution gives
\begin{equation}
\mathcal K[\bm b]\bm d_\mu-i\bm d_\mu'=0,
\qquad \mu={\rm u,m,d}.
\label{eq:four_node_pair_dark_transport_identities}
\end{equation}
Thus, all three dark states evolve without bright-state excitation or radiative loss. The bright parameter vector also satisfies $\mathcal K[\bm b]\bm b-i\bm b'=0$, but the amplitude of the corresponding bright state decays as $e^{-(\tau-\tau_i)/2}$ due to collective dissipation. Consequently, the effective single-excitation propagator can be expressed as
\begin{equation}
\begin{aligned}
\mathcal U_{\rm eff}(\tau,\tau_i)
={}&
\sum_{\mu={\rm u,m,d}}
|D_\mu(\tau)\rangle\langle D_\mu(\tau_i)|+e^{-(\tau-\tau_i)/2}
|B(\tau)\rangle\langle B(\tau_i)|.
\end{aligned}
\label{eq:four_node_rank_three_propagator}
\end{equation}
This expression allows us to determine the transmission capability of the protected single-excitation dark state space without explicitly solving the time-dependent evolution equation.

Using this propagator, we evaluate the upstream-to-downstream transfer matrix introduced in the main text,
\begin{equation}
M_{\rm ud}(\tau)=E_{\rm d}^\dagger\mathcal U_{\rm eff}(\tau,\tau_i)E_{\rm u},
\end{equation}
where $E_{\rm u}=(|1\rangle_1,|1\rangle_2)$ and $E_{\rm d}=(|1\rangle_3,|1\rangle_4)$. Since $|D_{\rm u}\rangle$ remains entirely within the upstream encoding space, it satisfies $E_{\rm d}^\dagger\mathcal U_{\rm eff}(\tau,\tau_i)|D_{\rm u}(\tau_i)\rangle=0$. The other upstream basis state is $|B_{\rm u}(\tau_i)\rangle=\sin\theta_i|B(\tau_i)\rangle+\cos\theta_i|D_{\rm m}(\tau_i)\rangle$. Its downstream component gives
\begin{equation}
\begin{aligned}
P_{\rm d}\mathcal U_{\rm eff}(\tau,\tau_i)P_{\rm u}
&=\mathcal A(\tau)|B_{\rm d}(\tau)\rangle\langle B_{\rm u}(\tau_i)|,\quad
\mathcal A(\tau)
&=e^{-(\tau-\tau_i)/2}\sin\theta_i\cos\theta(\tau)-\cos\theta_i\sin\theta(\tau).
\end{aligned}
\label{eq:four_node_rank_three_transfer_block}
\end{equation}
Here, $P_{\rm u}=E_{\rm u}E_{\rm u}^\dagger$, $P_{\rm d}=E_{\rm d}E_{\rm d}^\dagger$, and $\theta_i=\theta(\tau_i)$. The transfer matrix can be written as $M_{\rm ud}=\mathcal A\bm v_{\rm d}\bm v_{\rm u}^\dagger$, where $\bm v_{\rm u}$ and $\bm v_{\rm d}$ are normalized coefficient vectors in the corresponding two-dimensional encoding bases. Consequently, $M_{\rm ud}^\dagger M_{\rm ud}=|\mathcal A|^2\bm v_{\rm u}\bm v_{\rm u}^\dagger$, whose eigenvalues are $|\mathcal A|^2$ and zero. The transfer matrix therefore has singular values $\zeta_1=|\mathcal A|$ and $\zeta_2=0$. Under independent unitary transformations of the encoding bases, $M_{\rm ud}\to M_{\rm ud}'=V_{\rm d}^\dagger M_{\rm ud}V_{\rm u}$, giving $M_{\rm ud}'^\dagger M_{\rm ud}'=V_{\rm u}^\dagger(M_{\rm ud}^\dagger M_{\rm ud})V_{\rm u}$. Since unitary similarity preserves eigenvalues, the singular values remain unchanged under arbitrary choices of the upstream and downstream encoding bases. In the ideal transfer limit $\theta_i\to0$ and $\theta_f\to\pi/2$, we obtain $\mathcal A(\tau_f)\to-1$, giving $\zeta_1\to1$ while $\zeta_2$ remains zero. Thus, the complete protection condition preserves the entire three-dimensional single-excitation dark state space but supports only one independent transmission channel, regardless of the encoding-basis choice.

\begin{figure}[t]
\centering
\includegraphics[width=\linewidth]{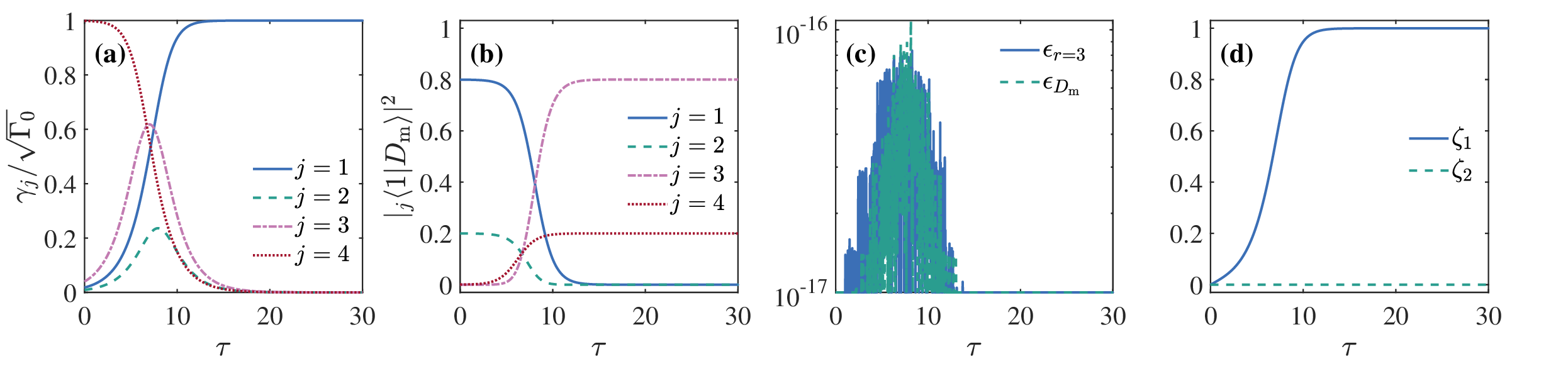}
\caption{
Complete rank-three protection in a four-node network
with $\Gamma=\Gamma_0$, $\tau_f=30$,
$\theta(0)=0.02$, and
$\eta_u(0)=\eta_d(0)=\arctan(\sqrt{0.2/0.8})$.
(a) Normalized node--waveguide coupling amplitudes.
(b) Node-resolved populations of the middle dark state $|D_{\rm m}\rangle$.
(c) Rank-three protection residual $\epsilon_{r=3}$ and middle-state transport residual $\epsilon_{D_{\rm m}}$.
(d) Singular values of the upstream-to-downstream transfer matrix $M_{\rm ud}$.
}
\label{fig:four_node_rank_three_pair}
\end{figure}

Figure~\ref{fig:four_node_rank_three_pair} illustrates the dynamics under the complete protection condition. Figure~\ref{fig:four_node_rank_three_pair}(a) shows the normalized coupling waveforms, while Fig.~\ref{fig:four_node_rank_three_pair}(b) shows the transfer of the middle dark state $|D_{\rm m}\rangle$ from the upstream to the downstream nodes. As shown in Fig.~\ref{fig:four_node_rank_three_pair}(c), both the protection residual $\epsilon_{r=3}=\|P_D(\mathcal K\bm b-i\bm b')\|$ and the dark-state transport residual $\epsilon_{D_{\rm m}}=\|\mathcal K\bm d_{\rm m}-i\bm d_{\rm m}'\|$ remain at the numerical floor. Figure~\ref{fig:four_node_rank_three_pair}(d) shows that $\zeta_1$ approaches unity, while $\zeta_2$ remains zero throughout the evolution. Thus, although the protection rank is $r=3$, the final transfer matrix has rank one, allowing only one independent component of the encoded state to reach the downstream nodes. This limitation motivates the reduced protection condition with $r=2$ discussed next.

We now construct the rank-two protected parameter subspace using an orthonormal frame $\Xi=(\bm x_1,\bm x_2)$ of dark parameter vectors, with $P_2=\Xi\Xi^\dagger$ and $P_DP_2=P_2$. The reduced protection condition becomes $\bm b^\dagger\Xi=0$ and $(I_4-\Xi\Xi^\dagger)(\mathcal K[\bm b]\Xi-i\Xi')=0$. We parameterize the protected parameter subspace and its orthogonal complement using the cosine--sine decomposition
\begin{equation}
\Xi(\bm q)=
\bigl[C_\theta R^T(\omega_{\rm u}),-S_\theta R^T(\omega_{\rm d})\bigr]^T,\quad
Z(\bm q)=
\bigl[S_\theta R^T(\omega_{\rm u}),C_\theta R^T(\omega_{\rm d})\bigr]^T,
\label{eq:four_node_rank_two_CS_frames}
\end{equation}
where $\bm q=(\theta_1,\theta_2,\omega_{\rm u},\omega_{\rm d})^T$, $C_\theta=\operatorname{diag}(\cos\theta_1,\cos\theta_2)$, $S_\theta=\operatorname{diag}(\sin\theta_1,\sin\theta_2)$, and \(R(\omega)=\left(\begin{smallmatrix}\cos\omega&-\sin\omega\\ \sin\omega&\cos\omega\end{smallmatrix}\right)\). These frames satisfy $\Xi^T\Xi=Z^TZ=I_2$ and $\Xi^TZ=0$. The angles $\theta_1$ and $\theta_2$ characterize the position of the protected parameter subspace relative to the two node pairs. Under the correspondence between the parameter space and the single-excitation subspace, $\theta_1=\theta_2=0$ gives $P_2=P_{\rm u}$, while $\theta_1=\theta_2=\pi/2$ gives $P_2=P_{\rm d}$.

We choose the normalized bright parameter vector within the complementary parameter subspace as
\begin{equation}
\bm b=Z\bm v_\xi,
\qquad
\bm v_\xi=
\begin{pmatrix}
\cos\xi,
\sin\xi
\end{pmatrix}^T.
\label{eq:four_node_rank_two_bright_direction}
\end{equation}
The remaining dark parameter vector is $\bm d_\perp=Z\bm v_\xi^\perp$, with $\bm v_\xi^\perp=(-\sin\xi,\cos\xi)^T$. This construction automatically satisfies $\bm b^T\Xi=0$. Projecting the reduced protection condition onto the complementary parameter subspace gives $Z^T\left[\mathcal K[\bm b]\Xi-i\Xi'\right]=0$. By defining the real matrix $\mathcal F(\bm q;\xi)=-iZ^T\mathcal K[\bm b]\Xi$, we obtain the principal-angle equations
\begin{equation}
\theta_1'=-\mathcal F_{11},
\qquad
\theta_2'=-\mathcal F_{22},
\label{eq:four_node_rank_two_principal_angle_rates}
\end{equation}
and the pair-rotation equations
\begin{equation}
\begin{pmatrix}
\sin\theta_1\cos\theta_2
&
-\cos\theta_1\sin\theta_2\\
-\sin\theta_2\cos\theta_1
&
\cos\theta_2\sin\theta_1
\end{pmatrix}
\begin{pmatrix}
\omega_{\rm u}'\\
\omega_{\rm d}'
\end{pmatrix}
=
-
\begin{pmatrix}
\mathcal F_{12}\\
\mathcal F_{21}
\end{pmatrix}.
\label{eq:four_node_rank_two_rotation_rates}
\end{equation}
Together, these equations determine the protected trajectory $\bm q(\tau)$ and the corresponding physical coupling waveforms $\bm\gamma(\tau)=\sqrt{\Gamma_0}\bm b(\tau)$ for a prescribed $\xi$, wherever the angular equations are nonsingular.

To examine the evolution of the two protected dark states, we introduce a transported parameter frame $W=DQ=(\bm w_1,\bm w_2)$, where $D=(\bm d_{\rm u},\bm d_{\rm m},\bm d_{\rm d})$ is the dark parameter frame corresponding to the dark states defined in the main text. The frames $W$ and $\Xi$ span the same protected parameter subspace, satisfying $WW^\dagger=\Xi\Xi^\dagger=P_2$, but differ by a unitary transformation within this subspace. The coefficient matrix $Q$ obeys
\begin{equation}
iQ'=h_DQ,\qquad h_D=D^\dagger\mathcal K[\bm b]D-iD^\dagger D',
\label{eq:four_node_rank_two_dark_frame_evolution}
\end{equation}
with $Q(\tau_i)=D^\dagger(\tau_i)\Xi(\tau_i)$. The corresponding protected dark states are $|w_\alpha\rangle=\sum_{j=1}^4w_{j\alpha}|1\rangle_j$, where $w_{j\alpha}$ are the components of $\bm w_\alpha$. Similarly, the remaining instantaneous dark state is $|D_\perp\rangle=\sum_{j=1}^4d_{\perp,j}|1\rangle_j$. The node-resolved populations $\mathcal P_{j\alpha}=|{}_j\langle1|w_\alpha\rangle|^2$ characterize the transport of the two protected dark states. The basis-independent evolution of the corresponding protected state subspace is quantified by
\begin{equation}
\mathcal O_{\rm u,d}(\tau)=\frac12\operatorname{Tr}[P_2(\tau)P_{\rm u,d}].
\label{eq:four_node_rank_two_overlaps}
\end{equation}

\begin{figure}[t]
\centering
\includegraphics[width=0.8\linewidth]{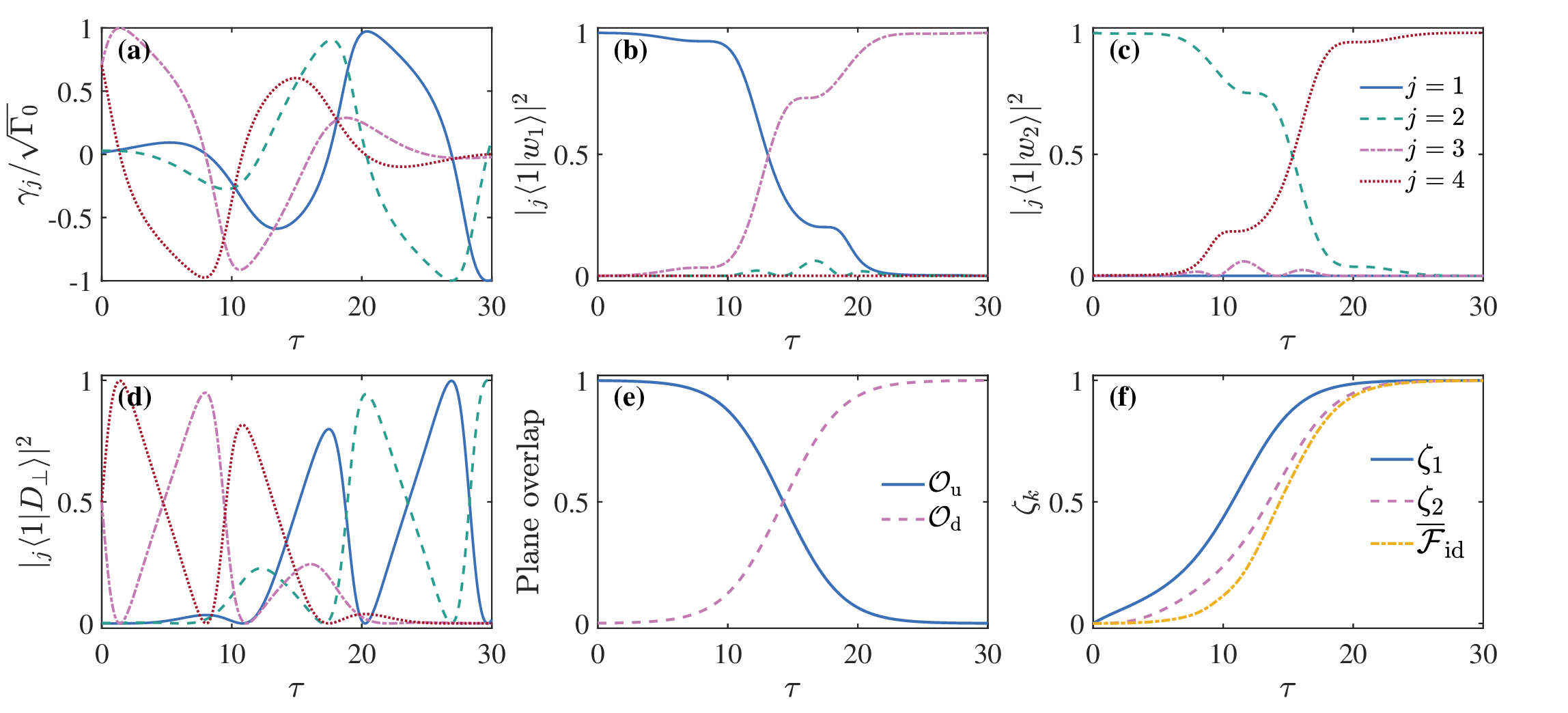}
\caption{
Four-node rank-two protected-subspace transfer for real couplings with $\Gamma=\Gamma_0$, $\tau_f=30$, $\xi=\pi/4$, and $\bm q(0)=(0.02,0.04,0,0)^T$.
(a) Normalized node--waveguide coupling amplitudes.
(b,c) Node-resolved populations of the two transported dark states $|w_1\rangle$ and $|w_2\rangle$.
(d) Node-resolved populations of the remaining instantaneous dark state $|D_\perp\rangle$.
(e) Overlaps $\mathcal O_{\rm u}$ and $\mathcal O_{\rm d}$.
(f) Transfer singular values $\zeta_1$, $\zeta_2$, and average logical-state transfer fidelity $\overline{\mathcal F}_{\rm id}$.
}
\label{fig:four_node_rank_two}
\end{figure}

Figure~\ref{fig:four_node_rank_two}(a) shows the coupling waveforms obtained from the rank-two protection equations. Figures~\ref{fig:four_node_rank_two}(b,c) show the transfer of the two protected dark states from the upstream to the downstream nodes, while Fig.~\ref{fig:four_node_rank_two}(d) shows the remaining instantaneous dark state, which lies outside the protected state subspace. The overlaps in Fig.~\ref{fig:four_node_rank_two}(e) confirm that the protected state subspace evolves from the upstream to the downstream encoding space. To verify that the transfer realizes the desired logical mapping, we calculate the average logical-state transfer fidelity~\cite{Pedersen2007}
\begin{equation}
\overline{\mathcal F}_{\rm id}
=
\frac{
\operatorname{Tr}(M_{\rm ud}^\dagger M_{\rm ud})
+
|\operatorname{Tr}M_{\rm ud}|^2
}{6}.
\label{eq:four_node_average_logical_fidelity}
\end{equation}
As shown in Fig.~\ref{fig:four_node_rank_two}(f), both singular values of $M_{\rm ud}$ approach unity, confirming nearly lossless transfer of the two-dimensional encoding space. The average logical-state transfer fidelity also approaches unity, demonstrating that the transfer realizes the desired logical mapping while preserving the relative amplitudes and phases of the encoded state. Thus, the rank-two protection condition enables the transfer of the whole two-dimensional encoding space, which cannot be achieved under the complete protection condition in the four-node construction considered here.

\sisection{Sensitivity to Coupling-Amplitude Errors}
\label{app:coupling_waveform_errors}

We derive the error scaling of the complete protection condition discussed in the main text. We assume fixed coupling phases and use a real, nonnegative coupling gauge. The designed and actual couplings are written as $\gamma_j^{\rm M}=\sqrt{\Gamma_0p_j^{\rm M}}$ and $\gamma_j^{\rm a}=\sqrt{\Gamma_{\rm a}p_j^{\rm a}}$, respectively, with $\sum_jp_j^x=1$ for $x={\rm M,a}$. For small amplitude errors $\gamma_j^{\rm a}=\gamma_j^{\rm M}(1+\eta_j)$, we obtain
\begin{equation}
\begin{aligned}
\delta\Gamma/\Gamma_0
&=2\bar\eta+O(\epsilon^2),\quad
\delta p_j
=2p_j^{\rm M}(\eta_j-\bar\eta)+O(\epsilon^2),
\end{aligned}
\label{eq:app_amplitude_error_expansion}
\end{equation}
where $\delta\Gamma=\Gamma_{\rm a}-\Gamma_0$, $\delta p_j=p_j^{\rm a}-p_j^{\rm M}$, $\bar\eta=\sum_jp_j^{\rm M}\eta_j$, and $\eta_j=O(\epsilon)$. The common error component changes the total coupling rate, while relative errors modify the normalized coupling strengths.

To quantify deviations from the complete protection condition, we define the probability-flow residual
\begin{equation}
r_j(t)
=
\dot p_j^{\rm a}(t)
-
\Gamma_{\rm a}(t)p_j^{\rm a}(t)
Q_j[\bm p^{\rm a}(t)].
\label{eq:app_probability_flow_residual}
\end{equation}
The complete protection condition requires $r_j=0$ for all nodes. Using the actual bright parameter vector $\bm b^{\rm a}=(\sqrt{p_1^{\rm a}},\ldots,\sqrt{p_N^{\rm a}})^T$ and the projector $P_D^{\rm a}=I_N-\bm b^{\rm a}(\bm b^{\rm a})^T$ onto the actual dark parameter space, we obtain
\begin{equation}
\begin{aligned}
\mathcal E_{\rm BD}(t)
&=
\left\|
P_D^{\rm a}
\left(
K_{\rm a}\bm b^{\rm a}
-i\dot{\bm b}^{\rm a}
\right)
\right\|
=
\frac12
\left[
\sum_{j=1}^{N}
\frac{|r_j(t)|^2}{p_j^{\rm a}(t)}
\right]^{1/2}.
\end{aligned}
\label{eq:app_BD_error_norm}
\end{equation}
The sum is evaluated over nonzero normalized coupling strengths, with endpoint zeros treated by continuity or finite regularization.

For bounded, smooth perturbations of magnitude $\epsilon$ and finite protocol duration, the residual is $O(\epsilon)$, inducing an $O(\epsilon)$ bright-state amplitude and an $O(\epsilon^2)$ bright-state population. Consequently,
\begin{equation}
\begin{aligned}
\max_t\mathcal E_{\rm BD}(t)=O(\epsilon),\quad
\max_t\langle P_B(t)\rangle_D=O(\epsilon^2),\quad
1-\langle P_D(T)\rangle_D=O(\epsilon^2).
\end{aligned}
\label{eq:app_generic_error_scaling}
\end{equation}
Here, $P_B(t)$ and $P_D(t)$ represent the projectors onto the actual single-excitation bright and dark state spaces, respectively, and $\langle\cdot\rangle_D$ denotes averaging over an orthonormal basis of the initial single-excitation dark state space. The populations are evaluated under the actual dynamics. The radiative loss also satisfies
\begin{equation}
\mathcal L_{\rm rad}(T)
=
\int_0^T
\Gamma_{\rm a}(t)
\langle P_B(t)\rangle_D\,dt
=
O(\epsilon^2),
\label{eq:app_radiative_loss_scaling}
\end{equation}
for bounded coupling rates. These relations establish the robustness scaling stated in the main text.

We first consider a common rescaling of all coupling amplitudes, $\gamma_j^{\rm a}(t)=\sqrt{\Gamma_{\rm a}(t)/\Gamma_0(t)}\,\gamma_j^{\rm M}(t)$, where $\Gamma_{\rm a}(t)=\Gamma_0(t)+\delta\Gamma(t)$. Since $p_j^{\rm a}=p_j^{\rm M}$, the trajectory of the normalized coupling strengths remains unchanged. If the designed laboratory-time dependence is retained, however, the probability-flow residual becomes
\begin{equation}
r_j^{\rm env}(t)
=
-\delta\Gamma(t)
p_j^{\rm M}(t)
Q_j[\bm p^{\rm M}(t)].
\label{eq:app_envelope_residual}
\end{equation}
Substituting into Eq.~\eqref{eq:app_BD_error_norm} gives
\begin{equation}
\mathcal E_{\rm BD}^{\rm env}(t)
=
\frac{|\delta\Gamma(t)|}{2}
\left[
\sum_j p_j^{\rm M}(t)
Q_j^2[\bm p^{\rm M}(t)]
\right]^{1/2}.
\label{eq:app_envelope_BD_error}
\end{equation}
Thus, the protection residual is first order in $\delta\Gamma$. It can be eliminated by adjusting the time dependence of the normalized coupling strengths to follow the actual reduced time $\tau_{\rm a}(t)=\int_0^t\Gamma_{\rm a}(s)\,ds$, rather than retaining the designed time dependence.

\begin{figure}[t]
\centering
\includegraphics[width=0.8\linewidth]{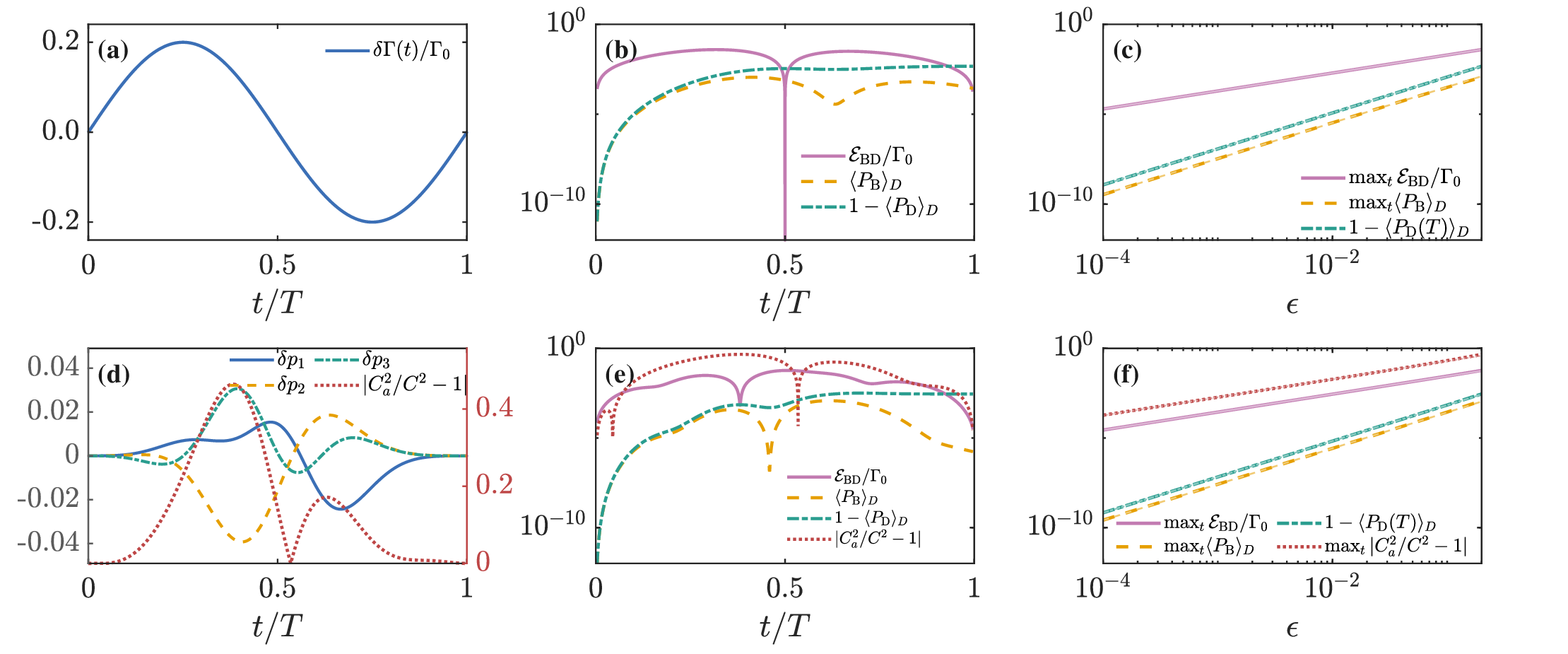}
\caption{
Robustness against common-mode and relative coupling-amplitude errors in a three-node network.
(a)--(c) Common-mode errors with $\gamma_j^{\rm a}=\sqrt{1+\epsilon\sin(2\pi t/T)}\,\gamma_j^{\rm M}$: (a) coupling-envelope distortion, (b) bright--dark protection residual, bright-state population, and dark-state population deficit, and (c) error scaling with $\epsilon$.
(d)--(f) Relative amplitude errors with $\Gamma_{\rm a}=\Gamma_0$: (d) normalized coupling-strength deviations $\delta p_j=p_j^{\rm a}-p_j^{\rm M}$ and invariant drift $|C_{\rm a}^2/C^2-1|$, (e) corresponding dynamical errors and invariant drift, and (f) error scaling with $\epsilon$.
The representative error strength is $\epsilon=0.20$ in (a), (b), (d), and (e).
Parameters are $T=1$, $\theta(0)=0.025\pi$, $\theta(T)=0.475\pi$, $C=1$, and $\Gamma_0=2T^{-1}\ln[\tan\theta(T)/\tan\theta(0)]$.
}
\label{fig:app_error}
\end{figure}

Figure~\ref{fig:app_error}(a)--(c) shows the effect of common-mode amplitude errors in the three-node network. Although the trajectory of the normalized coupling strengths, the invariant \(C\), and the total accumulated reduced time remain unchanged, the local evolution-rate deviation violates the complete protection condition, inducing a nonzero bright--dark protection residual \(\mathcal E_{\rm BD}\). The numerical results confirm that \(\mathcal E_{\rm BD}\) scales linearly with the error strength \(\epsilon\), whereas the bright-state population and final dark-state population deficit scale quadratically.

We next consider relative amplitude errors at a fixed total coupling rate $\Gamma_{\rm a}=\Gamma_0$. The implemented normalized coupling strengths are parameterized as
\begin{equation}
p_j^{\rm a}(t)
=
\frac{
p_j^{\rm M}(t)[1+\epsilon\varsigma_j(t)]
}{
\sum_{\ell}
p_\ell^{\rm M}(t)[1+\epsilon\varsigma_\ell(t)]
}.
\label{eq:app_ratio_error_model}
\end{equation}
To first order, $\delta p_j=\epsilon p_j^{\rm M}(\varsigma_j-\bar\varsigma)+O(\epsilon^2)$, where $\bar\varsigma=\sum_\ell p_\ell^{\rm M}\varsigma_\ell$. Substitution into Eq.~\eqref{eq:app_probability_flow_residual} gives
\begin{equation}
\begin{aligned}
r_j^{\rm rel}
={}&
\delta\dot p_j
-\Gamma_0
\left[
\delta p_jQ_j[\bm p^{\rm M}]
+p_j^{\rm M}\delta Q_j
\right]
+O(\epsilon^2),\quad
\delta Q_j
={}
\sum_{k>j}\delta p_k
-\sum_{k<j}\delta p_k.
\end{aligned}
\label{eq:app_ratio_residual_linear}
\end{equation}
For bounded perturbations and their derivatives, $r_j^{\rm rel}=O(\epsilon)$.

In the three-node network, the invariant $C^2=p_1p_3/p_2$ provides a direct measure of trajectory deformation. We define its value for the implemented couplings as \(C_{\rm a}^2(t)=p_1^{\rm a}(t)p_3^{\rm a}(t)/p_2^{\rm a}(t)\). A deviation of $C_{\rm a}^2(t)$ from the designed constant $C^2$ indicates that the implemented couplings depart from the original invariant trajectory. Figure~\ref{fig:app_error}(d)--(f) shows the effect of relative coupling-amplitude errors in the three-node network. Unlike common-mode errors, relative amplitude errors deform the dark parameter space trajectory, as evidenced by the nonzero invariant drift. The numerical results confirm that both the invariant drift and the bright--dark protection residual scale linearly with the error strength \(\epsilon\), whereas the bright-state population and final dark-state population deficit scale quadratically, consistent with Eq.~\eqref{eq:app_generic_error_scaling}.

\end{document}